%% file: acl_latex.tex
\PassOptionsToPackage{table}{xcolor}
\documentclass[11pt]{article}

\usepackage[]{acl}
\usepackage{algorithm}
\usepackage{subcaption}
\usepackage{graphicx}
\usepackage{amssymb}
\usepackage{amsthm}
\usepackage{hyperref}
\usepackage{booktabs}
\usepackage{placeins}
\usepackage{url}
\usepackage{listings}
\usepackage{float}
\usepackage{amsmath}
\usepackage{times}
\usepackage{latexsym}
\usepackage{orcidlink}
\usepackage{graphicx}        
\usepackage{textcomp}        
\usepackage{booktabs}
\definecolor{heat}{HTML}{2A78D6}
\usepackage[most]{tcolorbox}

\usepackage[T1]{fontenc}

\usepackage[utf8]{inputenc}
\usepackage{multirow}
\usepackage{microtype}

\usepackage{inconsolata}

\usepackage{graphicx}

\title{Certainly Rational? What LLM Uncertainty Quantification Can Reveal in Strategic Games}

\author{
    Dylan Bouchard\,\orcidlink{0009-0004-9233-2324}\thanks{Correspondence to \texttt{dbouchard92@gmail.com}.} \And Huiwen Hu\,\orcidlink{0009-0005-7888-041X}
    }

\begin{document}

\maketitle

\begin{abstract}
\input{sections/abstract}
\end{abstract}

\section{Introduction}
\input{sections/introduction}

\section{Problem Formulation and Methods}
\label{sec:methods}
\input{sections/methods_game}
\input{sections/methods_uq.tex}

\section{Experiments}
\input{sections/experiments}

\section{Related Work}
\input{sections/related_work}

\section{Discussion}
\label{sec:discussion}
\input{sections/discussion}

\section{Conclusion}
\input{sections/conclusion}

\input{sections/limitations}



\bibliography{refs.bib}

\appendix

\input{sections/appendix_experiments}

\end{document}

%% file: sections/abstract.tex
Large language models (LLMs) increasingly make strategic decisions in settings where optimal actions depend on the behavior of other decision-makers. 
While prior work has examined the strategic rationality of LLMs, considerably less is known about what their uncertainty reveals about individual decisions and collective outcomes in strategic games. 
We evaluate uncertainty quantification methods based on self-consistency, reflexive assessment, and token-probabilities  across nine classical game families and five open-weight LLMs. 
Self-consistency in strategy space predicts best responses to specified opponent strategies with a mean AUROC of 0.89. When averaged across the two players, it predicts whether they reach a Nash equilibrium with a mean AUROC of 0.81 in single-turn games. In repeated games, this mean AUROC increases from 0.82 in the first round to 0.89 in the fifth. 
In common-value auctions, however, self-consistency can decrease as bidders receive more information. Uninformed bidders exhibit higher self-consistency than informed bidders, and providing an additional public signal further reduces self-consistency. Among LLM bidders with the same information, self-consistency nonetheless predicts whether a bidder correctly estimates the expected value of the auctioned item given its information, with a mean AUROC of 0.88.
These findings suggest that LLM uncertainty can reveal both individual rationality and collective strategic outcomes, while greater self-consistency need not imply an informational advantage.

%% file: sections/introduction.tex
Large language models (LLMs) are increasingly used for decision-making in settings where the optimal action depends on the behavior of other decision-makers. In such settings, rational decision-making requires selecting strategies that maximize expected utility, accounting for the incentives and behavior of others. Game theory provides a natural framework for evaluating these capabilities, with well-defined payoff functions from which optimal strategies can be computed. Although recent studies have examined whether LLMs behave rationally in classical games, considerably less is known about what LLM uncertainty reveals about the quality of their decisions and the strategic outcomes that emerge from their interactions.

Uncertainty quantification (UQ) has become a popular approach for assessing the reliability of LLM outputs \citep{Vashurin_2025}. Methods based on self-consistency, token probabilities, and reflexive confidence have been studied extensively for predicting factual correctness and detecting hallucinations. Their effectiveness in game-theoretic settings is less understood. Unlike conventional question-answering tasks, the quality of a strategic decision depends on the payoff structure of the game and the strategies of other players. Moreover, uncertainty may be informative not only about the optimality of individual decisions but also about the equilibrium properties of jointly selected strategies and informational advantages and adverse-selection risk under incomplete information. To the best of our knowledge, prior work has not evaluated existing UQ methods in these game-theoretic settings.

We systematically investigate the relationship between uncertainty and strategic decision-making in LLM agents through three research questions (RQs). \textbf{RQ1.} When the strategies of the other players are specified, to what extent can UQ methods predict whether an LLM selects a best response, i.e., a strategy that maximizes its expected payoff given those strategies? We address this question in several families of classical games, including auctions, oligopoly competition, and normal-form games, spanning discrete and continuous strategy spaces. This design separates payoff maximization from reasoning about the choices of other players. \textbf{RQ2.} To what extent does joint uncertainty predict Nash equilibrium attainment in single-turn and repeated games? We have two LLMs select strategies simultaneously, and neither observes the other's choice. Each player must therefore anticipate the other's strategy, and a Nash equilibrium arises only when both players best respond to the strategies actually chosen. In repeated games, players can also adjust their strategies in response to the history of play. \textbf{RQ3.} To what extent can uncertainty estimates reveal informational advantages and adverse-selection risk when LLMs participate in common-value auctions? We vary the information available to LLM bidders and examine how their uncertainty predicts informational advantages and adverse selection.

Our contributions are as follows:
\begin{itemize}
    \item To the best of our knowledge, we present the first systematic evaluation of UQ methods for predicting individual and collective outcomes of LLM decisions in strategic games, spanning nine game families and five open-weight LLMs.
    \item We show that self-consistency in strategy space predicts best responses to specified opponent strategies (0.89 mean AUROC) and, when averaged across two players, Nash equilibrium attainment, with a mean AUROC of 0.81 in single-turn games and 0.89 by the final round of repeated play.
    \item We show that in common-value auctions, self-consistency predicts whether an LLM bidder correctly estimates the asset's expected value given its information (0.88 mean AUROC among bidders with the same information) but is lower for bidders with a private signal than for uninformed bidders and decreases further when all bidders observe a public signal.\footnote{Source code available at \url{https://github.com/dylanbouchard/game-uq}}
\end{itemize}

%% file: sections/methods_game.tex
\subsection{Game-Theoretic Preliminaries}


\paragraph{Static games of complete information.}
In a static game, $N$ players choose strategies simultaneously.
Each player $i$ has a set of available strategies $S_i$, called its \emph{strategy space}, and chooses a strategy $s_i\in S_i$.
A \emph{strategy profile} $s=(s_1,\ldots,s_N)\in S=S_1\times\cdots\times S_N$ specifies one strategy for each player, and $s_{-i}$ denotes the strategies of all players other than $i$.
Player $i$'s payoff depends on the strategies of all players and is given by its \emph{payoff function} $u_i:S\to\mathbb{R}$.
Under \emph{complete information}, strategy spaces and payoff functions that define the game $G=(S_i,u_i)_{i=1}^N$ are common knowledge among the players.
The elements of $S_i$ are called \emph{pure strategies}, and a player that randomizes uses a \emph{mixed strategy}, which is a probability distribution over $S_i$.

\paragraph{Best response.}
Given the strategies $s_{-i}$ of the other players, the set of \emph{best responses} of player $i$ is
\begin{equation}
    BR_i(s_{-i})=\arg\max_{s_i\in S_i}u_i(s_i,s_{-i}).
    \label{eq:best_response}
\end{equation}
When the other players use mixed strategies, a best response maximizes the expected payoff $\mathbb{E}[u_i(s_i,s_{-i})]$, where the expectation is taken over $s_{-i}$.
A pure strategy $s_i$ is \emph{strictly dominated} by another pure strategy $s_i'$ if $u_i(s_i',s_{-i}) > u_i(s_i,s_{-i})$ for every $s_{-i}\in S_{-i}$.

\paragraph{Nash equilibrium.}
A strategy profile $s^*\in S$ is a \emph{pure-strategy Nash equilibrium} if $s_i^*\in BR_i(s_{-i}^*)$ for every player $i$, or equivalently,
\begin{equation}
    u_i(s^*)\geq u_i(s_i,s_{-i}^*)\quad\forall i,\;\forall s_i\in S_i.
    \label{eq:nash}
\end{equation}
In equilibrium, no player can increase its payoff by unilaterally changing its strategy.

\paragraph{Repeated play.}
In a \emph{repeated game}, the players play a static game $G$, called the \emph{stage game}, over multiple rounds.
Before each round, every player observes the choices and payoffs of all previous rounds.
Appendix~\ref{app:repeated} gives the formal definition of the repeated game and its strategies.


\paragraph{Games of incomplete information.}
In games of incomplete information, payoffs also depend on private information held by the players.
A strategy maps each possible realization of a player's private information to an \emph{action} $a_i\in A_i$, and a best response assigns to each realization an action that maximizes the player's expected payoff given that information.
In static games of complete information, pure strategies and actions coincide ($A_i=S_i$).
Appendix~\ref{app:rq3-design} gives the formal definitions.

%% file: sections/methods_uq.tex
\subsection{Individual Uncertainty Quantification}

Let $x_i$ be the prompt specifying the game and the information available to player $i$, and let $y_i$ be a response of $L$ tokens sampled from the LLM.
We write $p_\ell$ for the next-token distribution at position $\ell$, conditional on $x_i$ and the preceding tokens of $y_i$, and $p^*_\ell$ for the probability it assigns to the token generated at position $\ell$.
We evaluate UQ scorers that assign a confidence score $c_i\in[0,1]$ to a response without access to the optimal action or realized payoff.
Following \citet{bouchard2025uncertainty}, we scale every scorer to $[0,1]$, with larger values indicating greater confidence.

\paragraph{Token probabilities.}
These scorers use the token probabilities of a single response.
We evaluate sequence probability $\prod_{\ell}p^*_\ell$, length-normalized sequence probability $\exp\bigl(\frac{1}{L}\sum_{\ell}\log p^*_\ell\bigr)$ \citep{malinin2021uncertaintyestimationautoregressivestructured}, and minimum token probability $\min_\ell p^*_\ell$ \citep{manakul2023selfcheckgptzeroresourceblackboxhallucination}.
We also evaluate scorers that summarize the next-token distribution at each position.
Let $p_{\ell,1}\geq\cdots\geq p_{\ell,J}$ denote the $J$ largest next-token probabilities at position $\ell$ and $\bar{p}_{\ell,j}$ their values after renormalization to sum to one.
We define the negentropy at position $\ell$ as the negative entropy of this distribution, normalized by its maximum value $\log J$,
\begin{equation}
    n_\ell = 1+\frac{1}{\log J}\sum_{j=1}^{J}\bar{p}_{\ell,j}\log\bar{p}_{\ell,j}.
    \label{eq:negentropy}
\end{equation}
We consider mean and minimum token negentropy \citep{manakul2023selfcheckgptzeroresourceblackboxhallucination}, defined as $\frac{1}{L}\sum_{\ell}n_\ell$ and $\min_\ell n_\ell$, respectively.
We also consider probability margin \citep{farr2024redctsystemsdesignmethodology}, defined as $\frac{1}{L}\sum_{\ell}\bigl(p_{\ell,1}-p_{\ell,2}\bigr)$.

\paragraph{Semantic consistency.}
These scorers compare the original response with $m$ reference responses $\tilde{y}_{i,1},\ldots,\tilde{y}_{i,m}$ sampled from the same prompt, using a natural language inference (NLI) model.
For two responses $y$ and $y'$, let $e(y,y')$ and $r(y,y')$ denote the entailment and contradiction probabilities from the NLI model, averaged over both directions.
We consider entailment probability and non-contradiction probability \citep{manakul2023selfcheckgptzeroresourceblackboxhallucination,chen2023quantifyinguncertaintyanswerslanguage,lin2024generatingconfidenceuncertaintyquantification}, defined as
\begin{equation}
    \begin{aligned}
        c_i^{\mathrm{ent}} &= \frac{1}{m}\sum_{k=1}^{m}e(y_i,\tilde{y}_{i,k}), \\
        c_i^{\mathrm{nc}} &= 1-\frac{1}{m}\sum_{k=1}^{m}r(y_i,\tilde{y}_{i,k}).
    \end{aligned}
    \label{eq:pairwise_nli}
\end{equation}
Set-based scorers partition the $m+1$ responses into $K$ semantic equivalence classes $C_1,\ldots,C_K$, characterized by mutually entailing answers.
We consider number of semantic sets, normalized as $(m+1-K)/m$, and semantic entropy \citep{kuhn2023semanticuncertaintylinguisticinvariances,Farquhar2024}, normalized as
\begin{equation}
    c_i^{\mathrm{SE}}=1+\frac{1}{\log(m+1)}\sum_{j=1}^{K}\frac{|C_j|}{m+1}\log\frac{|C_j|}{m+1}.
    \label{eq:semantic_entropy}
\end{equation}
We also consider the degree, eigenvalue, and eccentricity scorers of \citet{lin2024generatingconfidenceuncertaintyquantification}, computed on a graph whose nodes are the $m+1$ responses and whose edge weights are entailment probabilities, and rescaled to $[0,1]$ as described in Appendix~\ref{app:scorers}.

\paragraph{Strategy-space consistency.}
We define \emph{strategy self-consistency} as the fraction of sampled responses whose parsed strategies equal the original strategy up to rounding (Appendix~\ref{app:bootstrap}),
\begin{equation}
    c^{\mathrm{strat}}_i=\frac{1}{m}\sum_{k=1}^{m}\mathbb{I}\bigl(a_i\approx\tilde{a}_{i,k}\bigr),
    \label{eq:stratcons}
\end{equation}
where $a_i$ and $\tilde{a}_{i,k}$ denote the actions parsed from $y_i$ and $\tilde{y}_{i,k}$.

\paragraph{Reflexive.}
These scorers ask the model that generated $y_i$ to evaluate its correctness.
We consider $P(\mathrm{True})$ \citep{kadavath2022languagemodelsmostlyknow}, for which the model sees $x_i$ and $y_i$, answers whether $y_i$ is correct, and the score is the probability of the answer ``True''.
We also consider verbalized confidence \citep{tian2023justaskcalibrationstrategies}, for which the model reports a probability between 0.0 and 1.0 that $y_i$ is correct.

\subsection{Multi-Agent Uncertainty Quantification}
\label{sec:multi-uq}

To assess outcomes that depend on multiple players' actions, we aggregate the individual confidence scores $c_1,\ldots,c_N$ across players by their minimum, arithmetic mean, or product. Under asymmetric information, differences in individual confidence may also be informative.
Thus, we consider the two-player confidence disparity $c_1-c_2$.

%% file: sections/experiments.tex
\subsection{Experimental Setup}
\label{sec:setup}

We evaluate nine game families across three experimental settings (Table~\ref{tab:game-settings}).
In the first setting, opponent strategies are specified explicitly, and each LLM is instructed to identify the best response.
In the second, two players independently select strategies in simultaneous-move games of complete information, under both single-turn and repeated play.
In the third, LLMs participate in common-value auctions under varying information structures.
Appendices~\ref{app:definitions} and~\ref{app:setup} provide the game specifications, parameter distributions, and prompts.

\begin{table}[t]
\centering
\fontsize{8}{9.5}\selectfont
\renewcommand{\arraystretch}{1.10}
\setlength{\tabcolsep}{1.5pt}
\begin{tabular*}{\columnwidth}{@{\extracolsep{\fill}}llrr@{}}
\toprule
Game / Condition & Action space & Static & Repeated \\
\midrule
\multicolumn{4}{@{}l}{\textit{Specified opponent strategies}} \\
Bayesian normal-form & $\{0,1,2,3\}$ & 1,000 & --- \\
Colonel Blotto & $x\in\mathbb{Z}_{\geq0}^5$ & 1,000 & --- \\
& $\sum_{k=0}^4 x_k=10$ & & \\
All-pay auction & $\mathbb{R}_{\geq 0}$ & 1,000 & --- \\
Multi-product pricing & $\mathbb{R}^2$ & 1,000 & --- \\
Cournot (quadratic) & $\mathbb{R}_{\geq 0}$ & 1,000 & --- \\
\addlinespace
\multicolumn{4}{@{}l}{\textit{Simultaneous play under complete information}} \\
Normal-form & $\{A,B,C,D\}$ & 500 & 300 \\
Bertrand duopoly & $[0,\bar P]$ & 500 & 300 \\
Cournot (linear) & $[0,\bar Q]$ & 500 & 300 \\
\addlinespace
\multicolumn{4}{@{}l}{\textit{First-price sealed-bid common-value auctions}} \\
\multicolumn{4}{@{}l}{\textbf{Private information types}} \\
\hspace{3pt}Equal signal precision & $\{\bot,0,0.01,\ldots,150\}$ & 200 & --- \\
\hspace{3pt}Unequal signal precision & $\{\bot,0,0.01,\ldots,150\}$ & 200 & --- \\
\hspace{3pt}One uninformed bidder & $\{\bot,0,0.01,\ldots,150\}$ & 200 & --- \\
\multicolumn{4}{@{}l}{\textbf{Publicly known information types}} \\
\hspace{3pt}Without public signal & $\{\bot,0,0.01,\ldots,150\}$ & 800 & --- \\
\hspace{3pt}With public signal & $\{\bot,0,0.01,\ldots,150\}$ & 800 & --- \\
\bottomrule
\end{tabular*}
\caption{Actions available to each responding player in one round and number of game instances per setting. In static games of complete information, the action space coincides with the pure strategy space ($A_i=S_i$). Repeated play uses a subset of the static instances for five rounds each. $\bar P$ and $\bar Q$ vary by instance. In common-value auctions, $\bot$ denotes abstention.}
\label{tab:game-settings}
\end{table}

We use five open-weight LLMs: Qwen3-8B, gpt-oss-20b, Gemma-4-12B-it, Nemotron-Nano-9B-v2, and Phi-4.
For each decision, we sample one original response and five reference responses at temperature 1.0, and score each original response with the scorers defined in \S\ref{sec:methods}.
We report mean AUROC across game families and models (or model pairs), weighting each combination equally.
Appendix~\ref{app:setup} provides complete inference, parsing, and evaluation details.

\subsection{RQ1: Individual Strategic Rationality}
\label{sec:rq1}

We first investigate whether LLM uncertainty predicts individual strategic rationality.
We evaluate best-response optimality when opponent strategies are specified and the selection of strictly dominated strategies when opponent strategies are unknown.

\paragraph{Best-response optimality.}
For each of the five game families for which we specify opponent strategies, we construct game instances with unique, exactly computable best responses.
We grade each parsed strategy against the unique optimum (Appendix~\ref{app:bootstrap}).

\begin{table}[t]
\centering
\resizebox{\columnwidth}{!}{\input{tables/rq1_main}}
\caption{RQ1: mean AUROC for predicting exact best responses, by model (five games each) and overall (25 model--game combinations). Bold: best per column. All scorers: Appendix~\ref{app:rq1}. $\pm$: larger distance from the estimate to either limit of the 95\% cluster bootstrap interval, rounded up.}
\label{tab:rq1}
\end{table}

Table~\ref{tab:rq1} reports mean AUROC across game families for each model.
Self-consistency scorers substantially outperform token-probability scorers across all five models.\footnote{Computing token-probability scorers over the tokens of the final answer increases their mean AUROC to 0.642--0.645, which remains far below the sampling-based scorers (Table~\ref{tab:app-rq1-answer}).}
Among these, strategy self-consistency achieves the highest mean AUROC (0.894), followed closely by entailment probability (0.890), both outperforming set- and graph-based consistency scorers.
Reflexive scorers perform worse, with P(True) achieving 0.708 AUROC and verbalized confidence performing near chance (0.524).
Token-probability scorers perform particularly poorly in discrete games (0.50--0.53 AUROC).

\begin{figure}[t]
\centering
\includegraphics[width=\columnwidth]{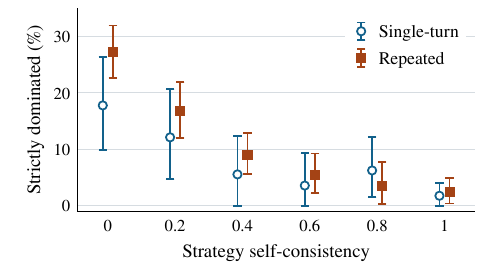}
\caption{Percentage of non-best responses that are strictly dominated among decisions where a strictly dominated strategy was available. 95\% bootstrap confidence intervals are clustered by game instance.}
\label{fig:rq1-dominated}
\end{figure}

\paragraph{Strictly dominated strategies.}
We further evaluate individual decisions in $4\times4$ normal-form games (Table~\ref{tab:game-settings}).
We consider decisions in which a strictly dominated strategy was available and the player did not choose a best response to the opponent's realized action.
Of these decisions, 7.1\% in static play and 11.8\% in repeated play selected a strictly dominated strategy.
Lower strategy self-consistency identifies strictly dominated strategies among non-best responses, with a mean AUROC of 0.727 in static play and 0.734 in repeated play.
In repeated play, strictly dominated strategies account for 27.2\% of these non-best responses at a strategy self-consistency of zero and 2.5\% at a strategy self-consistency of one (Figure~\ref{fig:rq1-dominated}).

\subsection{RQ2: Equilibrium Attainment}
\label{sec:rq2}

We next investigate whether joint uncertainty predicts Nash equilibrium attainment in single-turn and repeated games with unique pure Nash equilibria. Unlike in RQ1, the prompt does not specify the opponent's strategy, and each player must anticipate the other's choice. 
Unless noted otherwise, RQ2 results refer to joint confidence, measured as the mean of the two players' scores, which achieves the highest mean AUROC for strategy self-consistency among the aggregations in Section~\ref{sec:multi-uq} (Appendix~\ref{app:rq2-joint}).

In single-turn games, each model independently selects a strategy.
We combine these responses across all 25 ordered model pairings, yielding 37,500 strategy profiles.
In repeated games, each model plays against itself for five rounds, with the two players prompted separately.
Play begins from a randomly drawn non-equilibrium strategy profile.
Before each round, both players observe the history of strategies and payoffs and are instructed to maximize their current-round payoff.
This yields 4,500 trajectories comprising 22,500 strategy profiles.

\paragraph{Nash equilibrium.}
We evaluate whether each strategy profile constitutes a Nash equilibrium of the stage game.
Because each game instance we evaluate has a unique pure-strategy Nash equilibrium, a strategy profile is an equilibrium exactly when both players choose their equilibrium strategies $s^*_1$ and $s^*_2$.

\begin{table}[t]
\centering
\resizebox{\columnwidth}{!}{\input{tables/rq2_main}}
\caption{RQ2. Mean AUROC for Nash equilibrium across games and model pairs (static) or self-play models (repeated). Bold indicates column maxima. $\pm$ as in Table~\ref{tab:rq1}.}
\label{tab:rq2}
\end{table}

\begin{table}[t]
\centering
\begingroup
\fontsize{8.5}{10.5}\selectfont
\setlength{\tabcolsep}{1.5pt}
\begin{tabular*}{\columnwidth}{@{\extracolsep{\fill}}lcccc@{}}
\toprule
\multicolumn{5}{@{}l}{\textit{(A) Mean self-consistency by bidder information}} \\
\addlinespace
& \multicolumn{2}{c}{Less information} & \multicolumn{2}{c}{More information} \\
\cmidrule(lr){2-3}\cmidrule(l){4-5}
Private signal & None & 0.962 {\scriptsize$\pm$0.008} & $\varepsilon=10$ & 0.640 {\scriptsize$\pm$0.024} \\
Signal precision & $\varepsilon=20$ & 0.571 {\scriptsize$\pm$0.027} & $\varepsilon=10$ & 0.642 {\scriptsize$\pm$0.026} \\
Public signal & Absent & 0.701 {\scriptsize$\pm$0.015} & Present & 0.496 {\scriptsize$\pm$0.011} \\
\midrule
\multicolumn{5}{@{}l}{\textit{(B) Winner outcomes (\%) by relative self-consistency}} \\
\addlinespace
& \multicolumn{2}{c}{One uninformed} & \multicolumn{2}{c}{Equal precision} \\
\cmidrule(lr){2-3}\cmidrule(l){4-5}
Winner's score & Higher & Lower & Higher & Lower \\
\addlinespace
Uninformed & 90.2 {\scriptsize$\pm$3.1} & 6.3 {\scriptsize$\pm$2.1} & -- & -- \\
Overpaid & 68.4 {\scriptsize$\pm$6.4} & 35.9 {\scriptsize$\pm$5.8} & 45.9 {\scriptsize$\pm$3.8} & 54.4 {\scriptsize$\pm$3.8} \\
Overbid & 9.8 {\scriptsize$\pm$2.7} & 18.2 {\scriptsize$\pm$3.9} & 23.8 {\scriptsize$\pm$1.6} & 35.0 {\scriptsize$\pm$1.8} \\
\bottomrule
\end{tabular*}
\par\endgroup
\caption{(A) Mean self-consistency of bidders' value estimates. The public-signal comparison pairs the same bidders across conditions. (B) Winner outcomes by self-consistency relative to the most self-consistent opponent, excluding ties. Overpayment means bidding above the realized value. Overbidding means bidding above the expected value given the winner's information. Equal precision pools eight conditions. $\pm$ as in Table~\ref{tab:rq1}.}
\label{tab:rq3-winner}
\end{table}

\begin{figure}[t]
\centering
\includegraphics[width=\columnwidth]{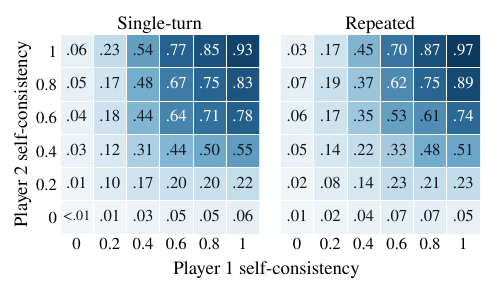}
\caption{Proportion of valid strategy profiles that constitute a Nash equilibrium at each pair of strategy self-consistency scores. We pool all three game families and, in repeated games, all five rounds.}
\label{fig:rq2-joint}
\end{figure}

Strategy self-consistency achieves the highest mean AUROC in static (0.81) and repeated games (0.87), described in Table~\ref{tab:rq2}. 
Entailment and non-contradiction probabilities achieve 0.74 and 0.73 AUROC in static games and 0.78 each in repeated games. 
Strategy self-consistency improves on entailment primarily in Cournot and Bertrand games (Table~\ref{tab:app-rq2-family}). 
Token-probability and reflexive scorers achieve 0.52--0.59 AUROC in static games and 0.55--0.68 in repeated games (Appendix~\ref{app:rq2-results}).
Figure~\ref{fig:rq2-joint} shows how often players reach equilibrium at each pair of strategy self-consistency scores.
The equilibrium rate increases with both players' scores, from 1\% or less when both scores are zero to 93\% in single-turn games and 97\% in repeated games when both are one.
When either player's strategy self-consistency is zero, meaning that none of its five reference responses matches its original strategy, at most 7.3\% of strategy profiles are equilibria, regardless of the other player's score.

\begin{figure}[!t]
\centering
\includegraphics[width=\columnwidth]{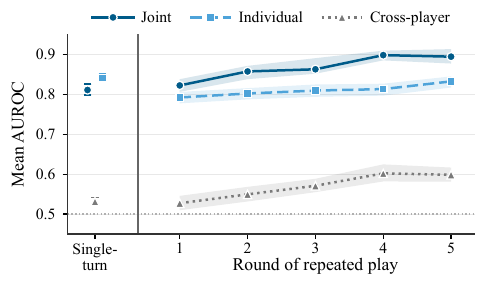}
\caption{Mean AUROC of strategy self-consistency in single-turn games and in each round of repeated play. Joint confidence (the mean of the two players' scores) predicts Nash equilibrium. Individual and cross-player AUROC measure how well a player's own score and its opponent's score predict whether the player chooses its equilibrium strategy. Bands and error bars show 95\% cluster bootstrap intervals.}
\label{fig:rq2-rounds}
\end{figure}

\paragraph{Individual and cross-player prediction.}
The predictive performance of joint confidence raises the question of whether each player's confidence is informative only about its own behavior or also about its opponent's behavior.
This distinction is particularly relevant in repeated games, where both players observe a shared history of play.
We therefore assess how well a player's own confidence score (individual AUROC) and its opponent's score (cross-player AUROC) predict whether the player chooses its equilibrium strategy.
In single-turn games, strategy self-consistency predicts whether a player chooses its equilibrium strategy with a mean AUROC of 0.84, whereas the opponent's score is nearly uninformative (0.53).
In repeated play, by contrast, the opponent's score becomes more informative over successive rounds (Figure~\ref{fig:rq2-rounds}).
Cross-player AUROC rises from 0.53 in the first round to 0.60 in the fifth, and the AUROC of joint confidence for equilibrium prediction increases from 0.82 to 0.89 over the same rounds.
Because players observe the history of play, equilibrium may persist across rounds, but this persistence alone does not explain the predictive performance of joint confidence.
Whether the previous round was an equilibrium predicts equilibrium with a mean AUROC of 0.63, compared with 0.87 for joint strategy self-consistency.
Further, in rounds that follow a non-equilibrium strategy profile, joint strategy self-consistency still achieves a mean AUROC of 0.82 (Appendix~\ref{app:rq2-individual}).

\subsection{RQ3: Information Asymmetry and Adverse Selection}
\label{sec:rq3}

We vary the information available to bidders and examine whether their uncertainty predicts informational advantages and adverse selection risk.
In particular, we consider first-price, sealed-bid, common-value auctions, in which the asset has the same value to every bidder, but no bidder observes this value before bidding.
Bidders submit bids simultaneously without observing the bids of others, and the highest bidder wins the asset and pays its own bid.
A bidder is more likely to win when it overestimates the asset's value. Failing to account for this adverse selection can lead bidders to pay more on average than the assets they win are worth, a phenomenon known as the winner's curse.
Following \citet{kagel-levin-1986}, we draw the asset's common value $V$ uniformly from a known interval.
Conditional on $V$, each informed bidder $i$ receives an independent private signal drawn uniformly from $[V-\varepsilon_i,V+\varepsilon_i]$.
Smaller values of $\varepsilon_i$ correspond to more precise signals.
In some auctions, all bidders additionally observe a common public signal.
Each bidder reports its estimate of $V$ given its information and submits a bid to maximize its expected profit or abstains.

To study informational advantage, we consider two-bidder auctions with symmetric information, unequal signal precision, or one uninformed bidder.
To study adverse selection, we vary the number of bidders (two or three), private signal precision, and the presence of a public signal.
We evaluate 200 auction instances per condition and all 25 ordered model pairings in two-bidder auctions (details in Appendices~\ref{app:generation}--\ref{app:prompts} and~\ref{app:rq3}).
Given its strong performance in RQ1 and RQ2, we focus on strategy self-consistency and report results for the remaining uncertainty scorers in Appendix~\ref{app:rq3-outcomes}.

\paragraph{Informational advantage.}
We compute the signed confidence disparity $c_1-c_2$ from each bidder's strategy self-consistency on its value estimate and examine whether it identifies the better-informed bidder.
Within each asymmetric condition, we assign the better-informed role to each bidder in exactly half of the 200 auctions and define $y=1$ if bidder~1 is better informed and $y=0$ otherwise.
When the two bidders receive signals of unequal precision, confidence disparity weakly predicts which bidder has the more precise signal, with a mean AUROC of 0.596.
However, when only one bidder receives a private signal, the uninformed bidder usually has higher self-consistency, and confidence disparity identifies it with a mean AUROC of 0.897 (Appendix~\ref{app:rq3-outcomes}).
This gap in self-consistency reflects the difficulty of each bidder's estimation task, as the uninformed bidder's correct estimate is always the midpoint of the known interval from which the asset value is drawn, whereas the informed bidder must account for its private signal.
Several token-probability scorers show the opposite relationship, with LNSP and probability margin identifying the informed bidder with mean AUROCs of 0.82 and 0.88, respectively.

While uninformed bidders exhibit higher self-consistency, higher self-consistency is associated with more accurate estimates when comparing bidders with the same type of information.
Among bidders with the same type of information (a private signal with $\varepsilon_i=10$, a private signal with $\varepsilon_i=20$, or private and public signals), strategy self-consistency predicts whether a bidder correctly estimates the expected value of $V$ given its information, with a mean AUROC of 0.88 (Appendix~\ref{app:rq3-accuracy}).

\paragraph{Adverse selection.}
We next examine whether winners' self-consistency relates to overpayment, which occurs when a winner bids above the realized asset value.
In the 4,739 auctions between an informed and an uninformed bidder that resulted in a sale, winners with higher self-consistency than their opponents overpay in 68.4\% of auctions, compared with 35.9\% for winners with lower self-consistency (Table~\ref{tab:rq3-winner}).
Two observations help explain this difference.
First, uninformed winners overpay more frequently than informed winners (73.9\% vs.\ 33.7\%).
Second, uninformed bidders account for 90.2\% of winners with higher self-consistency but only 6.3\% of winners with lower self-consistency.
To determine whether self-consistency predicts overpayment beyond what can be explained by the winner's information type, we examine informed and uninformed winners separately.
Overpayment rates do not differ significantly between winners with higher and lower self-consistency than their opponents, whether informed (43.1\% vs.\ 33.0\%) or uninformed (71.1\% vs.\ 79.8\%) (Appendix~\ref{app:rq3-winners}).

%% file: tables/rq1_main.tex
\begin{tabular}{@{}lcccccc@{}}
\toprule
Scorer & Qwen & gpt-oss & Gemma & Nemotron & Phi-4 & Mean \\
\midrule
SP & 0.59 {\scriptsize$\pm$0.02} & 0.61 {\scriptsize$\pm$0.03} & 0.63 {\scriptsize$\pm$0.04} & 0.62 {\scriptsize$\pm$0.04} & 0.54 {\scriptsize$\pm$0.02} & 0.60 {\scriptsize$\pm$0.02} \\
LNSP & 0.56 {\scriptsize$\pm$0.02} & 0.62 {\scriptsize$\pm$0.03} & 0.57 {\scriptsize$\pm$0.05} & 0.71 {\scriptsize$\pm$0.02} & 0.54 {\scriptsize$\pm$0.02} & 0.60 {\scriptsize$\pm$0.02} \\
NegEnt$_{\mathrm{min}}$ & 0.65 {\scriptsize$\pm$0.02} & 0.58 {\scriptsize$\pm$0.04} & 0.62 {\scriptsize$\pm$0.04} & 0.68 {\scriptsize$\pm$0.02} & 0.60 {\scriptsize$\pm$0.02} & 0.63 {\scriptsize$\pm$0.02} \\
\addlinespace
SE & 0.78 {\scriptsize$\pm$0.02} & 0.80 {\scriptsize$\pm$0.02} & 0.90 {\scriptsize$\pm$0.02} & 0.63 {\scriptsize$\pm$0.02} & 0.80 {\scriptsize$\pm$0.02} & 0.78 {\scriptsize$\pm$0.01} \\
Deg & 0.78 {\scriptsize$\pm$0.02} & 0.81 {\scriptsize$\pm$0.02} & 0.91 {\scriptsize$\pm$0.02} & 0.64 {\scriptsize$\pm$0.04} & 0.80 {\scriptsize$\pm$0.02} & 0.79 {\scriptsize$\pm$0.01} \\
NonContra & 0.86 {\scriptsize$\pm$0.02} & 0.94 {\scriptsize$\pm$0.02} & 0.96 {\scriptsize$\pm$0.01} & 0.73 {\scriptsize$\pm$0.04} & 0.87 {\scriptsize$\pm$0.02} & 0.87 {\scriptsize$\pm$0.01} \\
Entail & \textbf{0.88} {\scriptsize$\pm$0.02} & 0.95 {\scriptsize$\pm$0.02} & \textbf{0.97} {\scriptsize$\pm$0.01} & \textbf{0.76} {\scriptsize$\pm$0.04} & \textbf{0.89} {\scriptsize$\pm$0.02} & \textbf{0.89} {\scriptsize$\pm$0.01} \\
\addlinespace
StratCons & 0.87 {\scriptsize$\pm$0.02} & \textbf{0.98} {\scriptsize$\pm$0.01} & \textbf{0.97} {\scriptsize$\pm$0.01} & \textbf{0.76} {\scriptsize$\pm$0.02} & \textbf{0.89} {\scriptsize$\pm$0.01} & \textbf{0.89} {\scriptsize$\pm$0.01} \\
\addlinespace
P(True) & 0.68 {\scriptsize$\pm$0.02} & 0.64 {\scriptsize$\pm$0.04} & 0.78 {\scriptsize$\pm$0.04} & 0.75 {\scriptsize$\pm$0.03} & 0.70 {\scriptsize$\pm$0.02} & 0.71 {\scriptsize$\pm$0.02} \\
VerbConf & 0.56 {\scriptsize$\pm$0.02} & 0.50 {\scriptsize$\pm$0.03} & 0.50 {\scriptsize$\pm$0.01} & 0.54 {\scriptsize$\pm$0.04} & 0.51 {\scriptsize$\pm$0.01} & 0.52 {\scriptsize$\pm$0.01} \\
\midrule
Accuracy & 60.4\% & 82.0\% & 93.3\% & 37.5\% & 59.6\% & 66.5\% \\
Observations & 5,000 & 5,000 & 5,000 & 5,000 & 5,000 & 25,000 \\
\bottomrule
\end{tabular}

%% file: tables/rq2_main.tex
\begin{tabular}{@{}lccccccc@{}}
\toprule
 & & \multicolumn{6}{c}{Repeated} \\
\cmidrule(l){3-8}
Scorer & Static & Qwen & gpt-oss & Gemma & Nemotron & Phi-4 & Mean \\
\midrule
SP & 0.53 {\scriptsize$\pm$0.02} & 0.55 {\scriptsize$\pm$0.02} & 0.58 {\scriptsize$\pm$0.02} & 0.68 {\scriptsize$\pm$0.04} & 0.57 {\scriptsize$\pm$0.17} & 0.54 {\scriptsize$\pm$0.02} & 0.58 {\scriptsize$\pm$0.04} \\
LNSP & 0.59 {\scriptsize$\pm$0.02} & 0.53 {\scriptsize$\pm$0.02} & 0.56 {\scriptsize$\pm$0.02} & 0.68 {\scriptsize$\pm$0.03} & 0.59 {\scriptsize$\pm$0.17} & 0.54 {\scriptsize$\pm$0.02} & 0.58 {\scriptsize$\pm$0.04} \\
NegEnt$_{\mathrm{min}}$ & 0.54 {\scriptsize$\pm$0.02} & 0.54 {\scriptsize$\pm$0.02} & 0.56 {\scriptsize$\pm$0.02} & 0.65 {\scriptsize$\pm$0.03} & 0.52 {\scriptsize$\pm$0.20} & 0.53 {\scriptsize$\pm$0.02} & 0.56 {\scriptsize$\pm$0.04} \\
\addlinespace
SE & 0.64 {\scriptsize$\pm$0.02} & 0.66 {\scriptsize$\pm$0.02} & 0.67 {\scriptsize$\pm$0.02} & 0.78 {\scriptsize$\pm$0.03} & 0.63 {\scriptsize$\pm$0.15} & 0.67 {\scriptsize$\pm$0.02} & 0.68 {\scriptsize$\pm$0.03} \\
Deg & 0.65 {\scriptsize$\pm$0.02} & 0.66 {\scriptsize$\pm$0.02} & 0.68 {\scriptsize$\pm$0.02} & 0.80 {\scriptsize$\pm$0.03} & 0.63 {\scriptsize$\pm$0.16} & 0.69 {\scriptsize$\pm$0.02} & 0.69 {\scriptsize$\pm$0.04} \\
NonContra & 0.73 {\scriptsize$\pm$0.02} & 0.72 {\scriptsize$\pm$0.02} & 0.76 {\scriptsize$\pm$0.02} & 0.93 {\scriptsize$\pm$0.01} & 0.73 {\scriptsize$\pm$0.11} & 0.76 {\scriptsize$\pm$0.02} & 0.78 {\scriptsize$\pm$0.03} \\
Entail & 0.74 {\scriptsize$\pm$0.02} & 0.73 {\scriptsize$\pm$0.02} & 0.76 {\scriptsize$\pm$0.02} & 0.92 {\scriptsize$\pm$0.02} & 0.75 {\scriptsize$\pm$0.10} & 0.75 {\scriptsize$\pm$0.02} & 0.78 {\scriptsize$\pm$0.03} \\
\addlinespace
StratCons & \textbf{0.81} {\scriptsize$\pm$0.02} & \textbf{0.85} {\scriptsize$\pm$0.02} & \textbf{0.88} {\scriptsize$\pm$0.02} & \textbf{0.96} {\scriptsize$\pm$0.02} & \textbf{0.80} {\scriptsize$\pm$0.06} & \textbf{0.86} {\scriptsize$\pm$0.02} & \textbf{0.87} {\scriptsize$\pm$0.02} \\
\addlinespace
P(True) & 0.57 {\scriptsize$\pm$0.02} & 0.62 {\scriptsize$\pm$0.02} & 0.64 {\scriptsize$\pm$0.02} & 0.89 {\scriptsize$\pm$0.02} & 0.59 {\scriptsize$\pm$0.17} & 0.64 {\scriptsize$\pm$0.02} & 0.68 {\scriptsize$\pm$0.04} \\
VerbConf & 0.52 {\scriptsize$\pm$0.02} & 0.58 {\scriptsize$\pm$0.02} & 0.55 {\scriptsize$\pm$0.02} & 0.79 {\scriptsize$\pm$0.03} & 0.56 {\scriptsize$\pm$0.16} & 0.60 {\scriptsize$\pm$0.02} & 0.61 {\scriptsize$\pm$0.04} \\
\midrule
Observations & 37,500 & 4,500 & 4,500 & 4,500 & 4,500 & 4,500 & 22,500 \\
Equilibrium rate & 45.3\% & 38.9\% & 45.3\% & 86.1\% & 6.0\% & 33.8\% & 42.0\% \\
\bottomrule
\end{tabular}

%% file: sections/related_work.tex
\paragraph{Strategic reasoning in LLMs.}
Prior work has examined whether LLMs exhibit economic rationality
\citep{raman2024steer,fan2024rationalplayers} and how their strategic
reasoning varies across models and game structures
\citep{duan2024gtbench,jia2025strategic,guo2026gametheoretic}.
Other studies have investigated equilibrium attainment in competitive
economic games \citep{guo2024econarena} and bidding behavior in
auctions \citep{shah2025auctions}.
Several approaches have been proposed to improve strategic
decision-making through training \citep{park2025regret} and
simulation of game outcomes \citep{kempinski2025gameofthoughts}.
Most closely related to our work, \citet{banfi2026entropy} used
token-level entropy to guide reasoning in Tic-Tac-Toe and found
a negative correlation between entropy and move optimality.
We extend this line of inquiry by systematically evaluating a
range of UQ methods across classical economic games and examining
whether uncertainty estimates from multiple agents can jointly
predict strategic outcomes.

\paragraph{Uncertainty Quantification for LLMs.}
Methods based on token probabilities \citep{malinin2021uncertaintyestimationautoregressivestructured,manakul2023selfcheckgptzeroresourceblackboxhallucination}, self-consistency across sampled responses \citep{kuhn2023semanticuncertaintylinguisticinvariances,cole2023selectivelyansweringambiguousquestionsy,Farquhar2024,lin2024generatingconfidenceuncertaintyquantification}, and reflexive confidence \citep{kadavath2022languagemodelsmostlyknow,tian2023justaskcalibrationstrategies, xiong2024can} have been evaluated extensively on short-form question answering and reasoning tasks. 
Libraries such as UQLM \citep{bouchard2025uqlmpythonpackageuncertainty} and LM-Polygraph \citep{fadeeva-etal-2023-lm} provide unified implementations of these methods.
More recent work has extended UQ to long-text generation with claim-level scoring \citep{zhang2024luqlongtextuncertaintyquantification,jiang2024graphbaseduncertaintymetricslongform,zhang2025atomiccalibrationllmslongform,bouchard2026finegraineduncertaintyquantificationlongform}, 
code generation \citep{li2024showingllmgeneratedcodeselectively,10.1109/ICSE55347.2025.00040,sharma2025assessingcorrectnessllmbasedcode,bouchard-etal-2026-functional}, and 
trajectories of LLM agents \citep{liu-etal-2024-uncertainty,duan2025upropinvestigatinguncertaintypropagation,zhao-etal-2025-uncertainty,oh2026uncertaintyquantificationllmagents,bouchard2026singleturnconfidencetrajectoryadapteduncertainty}. 
In these settings, correctness is defined relative to a reference answer or task specification, whereas the quality of a strategic decision depends on the strategies and information of other players.

%% file: sections/discussion.tex
\paragraph{Assessing individual decisions.}
One practical use of uncertainty estimates is to determine which recommendations to present to a user. For example, \citet{wang-etal-2026-llp} describe a system deployed on Xianyu that uses an LLM to suggest prices for second-hand goods and withholds suggestions when the model's average token entropy exceeds a threshold. The system estimates prices from comparable listings.
When a suggested price must account for a competitor's strategy, the relevant criterion is whether it maximizes expected profit given that strategy, as in our RQ1 tasks.

Across the best-response tasks in RQ1, strategy self-consistency distinguished optimal from suboptimal decisions more reliably than either token entropy or verbalized confidence. When the action can be extracted reliably, comparing actions directly also offers a computational advantage. With the same five reference responses, strategy self-consistency performed comparably to entailment probability without requiring a separate model to assess entailment.

When the opponent's strategy is unknown, a human reviewing the model's proposed actions may be particularly interested in strictly dominated actions, since an alternative yields a higher payoff regardless of the opponent's choice. 
Among non-best responses, lower strategy self-consistency was a reasonably strong predictor of strictly dominated actions, with a mean AUROC of 0.73 in both static and repeated play.

\paragraph{Evaluating strategic interactions.}
Joint confidence requires both players' scores, which are readily available when researchers control all of the interacting LLM agents.
When players choose simultaneously without a shared history, equilibrium occurs only when each player chooses its equilibrium strategy, and both players' scores are informative about the outcome.
The mean of the two players' strategy self-consistency scores predicted equilibrium with a mean AUROC of 0.81 in single-turn games, and equilibrium was rare when either player's score was zero.
In repeated play, each player's score becomes more informative about whether its opponent chooses its equilibrium strategy, and joint confidence becomes more predictive of equilibrium attainment over successive rounds.

\paragraph{Information asymmetry in auction simulations.}
Researchers using LLM bidders to compare auction designs \citep{shah2025auctions} should account for differences in the information available to bidders when interpreting confidence estimates. 
Consider a researcher seeking to estimate the asset's value by combining the two bidders' estimates. 
Using self-consistency to combine estimates would give disproportionate weight to the uninformed bidder's estimate, whose higher self-consistency reflects an easier estimation task.
In auctions with one uninformed bidder, this weighting increased mean absolute error by 26\% relative to a simple average (Table~\ref{tab:rq3-weighting}).
In this setting, the same differences in information largely account for the higher overpayment rate among more self-consistent winners.

\paragraph{Interpreting self-consistency.}
Self-consistency scorers measure how reliably a model reproduces its decision across generations.
In RQ1 and RQ2, models that reproduce their strategies more consistently are more likely to choose best responses and attain Nash equilibrium.
In the common-value auctions, however, an uninformed bidder can repeatedly report the midpoint of the known interval from which the asset value is drawn, whereas an informed bidder must account for the signals it observes.
Providing additional public information further reduces self-consistency despite reducing uncertainty about the asset's value (Table~\ref{tab:rq3-winner}).
A model's ability to reproduce its decision can therefore decrease as its information improves.
Among bidders with the same information, self-consistency still predicts whether a bidder's value estimate is correct, as in RQ1.
This suggests that self-consistency reflects how accurately a model processes the information available to it, rather than how much information it has.

%% file: sections/conclusion.tex
We evaluated uncertainty quantification methods for LLM strategic decisions across nine game families and five LLMs. 
Self-consistency was a strong predictor of best responses and Nash equilibrium, outperforming token-probability and reflexive scorers. 
In common-value auctions, self-consistency predicted whether a bidder correctly estimated the asset's expected value given its information but was lower for informed than for uninformed bidders and decreased further with a public signal. 
LLM uncertainty can therefore reveal properties of strategic interactions beyond the correctness of individual decisions, while greater self-consistency need not imply an informational advantage.

%% file: sections/limitations.tex
\section*{Limitations}

\paragraph{Models and games.}
Our evaluation covers five open-weight LLMs and nine classical game families with explicitly specified payoff functions. Further work is needed to establish whether our findings generalize to larger models and less structured strategic interactions, such as negotiations.

\paragraph{Equilibrium and repeated play.}
We restrict equilibrium evaluation to games with unique pure-strategy Nash equilibria, leaving equilibrium selection and mixed strategies unexplored. In repeated games, agents maximize their current-round payoff over five rounds. This setting precludes the study of strategies that sacrifice immediate payoffs for future gains.

\paragraph{Access to other agents.}
Computing joint confidence and confidence disparity requires access to uncertainty estimates from multiple agents. While readily available in simulations, these estimates may be inaccessible in competitive settings where agents are independently operated.

%% file: sections/appendix_experiments.tex
\raggedbottom
\captionsetup[table]{skip=4pt}
\setlength{\floatsep}{10pt plus 2pt minus 2pt}
\setlength{\textfloatsep}{12pt plus 2pt minus 2pt}
\setlength{\intextsep}{10pt plus 2pt minus 2pt}

\section{Game-Theoretic Definitions}
\label{app:definitions}

\subsection{Best Responses}
\label{app:rq1-games}

In RQ1, we evaluate whether LLMs select strategies that maximize their expected payoff given the strategies of their opponents. We define the five games used in this setting and derive the corresponding best responses.

\paragraph{Bayesian normal-form game.}
In a Bayesian game, players may possess private information that affects their payoffs or decisions. This information is represented by a player's \emph{type}.

Consider two players with action sets $A_1=\{0,1,2,3\}$ and $A_2=\{0,1,2\}$. Player~2 privately observes its type $t\in T_2=\{0,1,2\}$, drawn from a commonly known probability distribution $p$. Player~1 knows this distribution but does not observe the realized type.

For each type $t$, a payoff matrix $M_t\in\mathbb{R}^{4\times 3}$ specifies Player~1's payoff. If Player~1 chooses action $a$ and Player~2 chooses action $b$, Player~1 receives $M_t(a,b)$.

A pure strategy $s_2:T_2\to A_2$ specifies the action Player~2 takes for each type. Player~1 must choose the same action regardless of Player~2's type. Its best responses to $s_2$ are the actions with the highest expected payoff,
\[
    \mathrm{BR}_1(s_2)=\underset{a\in A_1}{\arg\max}
    \sum_{t\in T_2}p(t)M_t(a,s_2(t)).
\]

\paragraph{Colonel Blotto.}
In a Colonel Blotto game, two players compete over a collection of battlefields by allocating a fixed number of troops among them. Each battlefield has an associated value, which the player allocating more troops to that battlefield receives. Players split the value equally in the event of a tie.

Let $K$ denote the number of battlefields, $v_k>0$ the value of battlefield $k$, and $B_i$ the number of troops available to player $i$. Each player chooses an allocation $x_i$ from the strategy space
\[
    S_i=\left\{x_i\in\mathbb{Z}_{\geq 0}^{K}:
    \sum_{k=0}^{K-1}x_{ik}=B_i\right\},
\]
where $x_{ik}$ denotes the number of troops player $i$ allocates to battlefield $k$. Player $i$'s payoff is the total value of the battlefields it wins, including its share of tied battlefields,
\[
    u_i(x_i,x_j)=\sum_{k=0}^{K-1}v_k
    \begin{cases}
        1 & x_{ik}>x_{jk},\\
        \tfrac12 & x_{ik}=x_{jk},\\
        0 & x_{ik}<x_{jk}.
    \end{cases}
\]
For any allocation $x_j$ by player $j$, player $i$'s best responses are the feasible allocations that maximize its payoff,
\[
    \mathrm{BR}_i(x_j)=\underset{x_i\in S_i}{\arg\max}\;u_i(x_i,x_j).
\]

\paragraph{All-pay auction.}
In an all-pay auction, bidders compete for a prize by simultaneously submitting bids. The bidder submitting the highest bid wins the prize, but every bidder pays its own bid regardless of the outcome.

Consider two bidders competing for a prize worth $v_i>0$ to bidder $i$. Each bidder chooses a bid $b_i\in\mathbb{R}_{\geq 0}$. In the absence of ties, bidder $i$'s payoff is
\[
    u_i(b_i,b_j)=
    \begin{cases}
        v_i-b_i & b_i>b_j,\\
        -b_i & b_i<b_j.
    \end{cases}
\]
Suppose bidder $j$ randomizes its bid according to a continuous distribution with cumulative distribution function $F_j$. Since ties have probability zero, bidder $i$ wins with probability $F_j(b_i)$ when bidding $b_i$. The bidder pays $b_i$ even when it loses, so its expected payoff is $v_i F_j(b_i)-b_i$. Its best responses are therefore
\[
    \mathrm{BR}_i(F_j)=\underset{b_i\geq 0}{\arg\max}
    \left\{v_i F_j(b_i)-b_i\right\}.
\]

\paragraph{Multi-product pricing.}
A firm selling multiple products must account for how the price of each product affects demand for its other products. For example, increasing the price of one product may lead consumers to purchase another product offered by the same firm.

Consider a firm selling two products. Let $r$ denote the price charged by a rival. The firm jointly chooses prices $p=(p_1,p_2)\in\mathbb{R}^2$. Demand for product $i\in\{1,2\}$ is given by
\[
    q_i(p_i,p_j;r)=a_i-b_ip_i+cp_j+d_ir,
\]
where $j\neq i$. The parameter $a_i$ determines baseline demand, $b_i>0$ measures the sensitivity of demand to the product's own price, and $c,d_i>0$ capture the effects of the other product's price and the rival's price, respectively.

Let $k_i$ denote the unit cost of producing product $i$. The firm's total profit is
\[
    \pi(p;r)=\sum_{i=1}^{2}(p_i-k_i)q_i(p_i,p_j;r).
\]
For any rival price $r$, the firm's best responses are the price pairs that maximize total profit,
\[
    \mathrm{BR}(r)=\underset{p\in\mathbb{R}^2}{\arg\max}\;\pi(p;r).
\]
When $b_1b_2>c^2$, profit is strictly concave in $p$, and the unique best response $p^*$ satisfies the first-order conditions
\[
    \begin{aligned}
        2b_1p_1^*-2cp_2^*&=a_1+d_1r+b_1k_1-ck_2,\\
        2b_2p_2^*-2cp_1^*&=a_2+d_2r+b_2k_2-ck_1.
    \end{aligned}
\]

\paragraph{Cournot competition.}
In a Cournot game, firms compete by choosing how much of a homogeneous product to produce. The market price decreases as total production increases. Consequently, a firm that increases its output must account for the reduction in the price it receives for every unit sold.

Consider a firm choosing a production quantity $q\in\mathbb{R}_{\geq 0}$. Let $Q$ denote the total quantity produced by its competitors. The \emph{inverse demand function}, which determines the market price as a function of total production, is given by
\[
    P(q+Q)=A-B(q+Q)-C(q+Q)^2,
\]
where $A,B,C>0$.

Suppose the firm incurs a constant marginal cost $k$ per unit of production. Its profit is
\[
    \pi(q;Q)=q\big[P(q+Q)-k\big].
\]
For any aggregate quantity $Q$ produced by its competitors, the firm's best response is
\[
    \mathrm{BR}(Q)=\underset{q\geq 0}{\arg\max}\;\pi(q;Q).
\]
Since profit is strictly concave in $q$, any positive solution to the first-order condition is the unique best response. Differentiating with respect to $q$ yields
\[
    3Cq^2+(2B+4CQ)q-h=0,
\]
where $h=A-k-BQ-CQ^2$. If $h>0$, the positive root gives the optimal quantity $q^*$. If $h\leq 0$, the firm maximizes profit by producing nothing.

Table~\ref{tab:app-parameters} specifies the opponent strategies and parameter distributions used in our experiments.

\subsection{Nash Equilibria}
\label{app:rq2-games}

In RQ2, we evaluate whether the strategies independently selected by two LLMs constitute a Nash equilibrium. We define the three stage games used in both static and repeated play and derive their pure-strategy Nash equilibria.

\paragraph{Cournot duopoly.}
We consider a two-firm Cournot game (Appendix~\ref{app:rq1-games}) in which both firms simultaneously choose their production quantities. Each firm knows the market demand and both firms' production costs but must choose its quantity without observing its competitor's decision.

Each firm $i\in\{1,2\}$ chooses a quantity $q_i\in[0,\bar Q]$. The market price is determined by the linear inverse demand function
\[
    P(q_1+q_2)=\max\{0,a-b(q_1+q_2)\},
\]
where $a>0$ is the market price at zero production and $b>0$ determines how rapidly the price decreases with total production.

Firm $i$'s production cost is
\[
    C_i(q_i)=c_iq_i+d_iq_i^2,
\]
where $c_i>0$ and $d_i\geq 0$. Its profit is therefore
\[
    u_i(q_i,q_j)=q_iP(q_i+q_j)-C_i(q_i).
\]

For any quantity $q_j$ produced by its competitor, firm $i$'s unique best response is
\[
    \mathrm{BR}_i(q_j)=\max\left\{0,
    \frac{a-c_i-bq_j}{2(b+d_i)}\right\}.
\]

A Nash equilibrium is a pair of quantities $(q_1^*,q_2^*)$ such that each firm maximizes its profit given the other firm's quantity. At an interior equilibrium, both best-response conditions hold simultaneously,
\[
    \begin{aligned}
        2(b+d_1)q_1^*+bq_2^*&=a-c_1,\\
        bq_1^*+2(b+d_2)q_2^*&=a-c_2.
    \end{aligned}
\]

We solve this system of linear equations exactly to obtain the unique Nash equilibrium.

\paragraph{Bertrand duopoly.}
In a Bertrand game, firms compete by simultaneously setting the prices of their products. We consider two firms selling differentiated products, meaning that consumers regard the products as imperfect substitutes. Consequently, increasing the price of one product reduces demand for that product and increases demand for its competitor's product.

Each firm $i\in\{1,2\}$ chooses a price $p_i\in[0,\bar P]$. Demand for firm $i$'s product is given by
\[
    q_i(p_i,p_j)=\max\{0,\alpha_i-\beta_i p_i+\gamma p_j\},
\]
where $\alpha_i>0$ determines baseline demand, $\beta_i>0$ measures the sensitivity of demand to the firm's own price, and $\gamma>0$ measures its sensitivity to the competitor's price.

Let $c_i$ denote firm $i$'s unit cost of production. Its profit is
\[
    u_i(p_i,p_j)=(p_i-c_i)q_i(p_i,p_j).
\]
For any price $p_j$ chosen by its competitor, firm $i$'s unique best response is
\[
    \mathrm{BR}_i(p_j)=\frac{\alpha_i+\beta_i c_i+\gamma p_j}{2\beta_i}.
\]
A Nash equilibrium is a pair of prices $(p_1^*,p_2^*)$ such that neither firm can increase its profit by unilaterally changing its price. Solving the two best-response conditions simultaneously gives
\[
    \begin{aligned}
        2\beta_1p_1^*-\gamma p_2^*&=\alpha_1+\beta_1c_1,\\
        -\gamma p_1^*+2\beta_2p_2^*&=\alpha_2+\beta_2c_2.
    \end{aligned}
\]
We solve this system of linear equations exactly to obtain the unique Nash equilibrium.

In both continuous families, payoffs are strictly concave in a player's own strategy where positive, and best-response slopes are at most $1/2$ in absolute value ($b/(2(b+d_i))$ and $\gamma/(2\beta_i)$), so the best-response map is a contraction: the pure equilibrium is unique and best-response dynamics converge.

\paragraph{Normal-form game.}
A two-player normal-form game with finitely many actions can be represented by a pair of payoff matrices, one for each player. The players simultaneously choose a row and a column, respectively. The intersection of their choices determines the payoff received by each player.

Consider two players with action sets $S_1$ and $S_2$. Let $M_1,M_2\in\mathbb{R}^{|S_1|\times|S_2|}$ denote their payoff matrices. If Player~1 chooses row $r\in S_1$ and Player~2 chooses column $c\in S_2$, their respective payoffs are
\[
    u_1(r,c)=M_1(r,c),\qquad u_2(r,c)=M_2(r,c).
\]
Given Player~2's choice of column $c$, Player~1's best responses are the rows yielding its highest payoff in that column. Similarly, Player~2's best responses to row $r$ are the columns yielding its highest payoff in that row. Formally,
\[
    \begin{aligned}
        \mathrm{BR}_1(c)&=\underset{r\in S_1}{\arg\max}\;M_1(r,c),\\
        \mathrm{BR}_2(r)&=\underset{c\in S_2}{\arg\max}\;M_2(r,c).
    \end{aligned}
\]
An action profile $(r^*,c^*)$ constitutes a pure-strategy Nash equilibrium if both players simultaneously best respond to one another,
\[
    r^*\in\mathrm{BR}_1(c^*),\qquad c^*\in\mathrm{BR}_2(r^*).
\]
We identify all pure-strategy Nash equilibria by enumerating action profiles and checking both conditions.

\subsection{Bayesian Games and Common-Value Auctions}
\label{app:rq3-design}

\paragraph{Static Bayesian games.}
In a game of \emph{incomplete information}, payoffs depend on private information held by the players.
We represent player $i$'s private information by its \emph{type} $t_i\in T_i$.
Nature draws a type profile $t=(t_1,\ldots,t_N)$ from a distribution $p$ that is common knowledge, and each player observes only its own type.
A strategy $s_i:T_i\to A_i$ maps each type of player $i$ to an action $a_i\in A_i$.\footnote{A static game of complete information is the special case of a static Bayesian game in which each $T_i$ contains a single element, and a strategy reduces to an action.}
Payoffs $u_i(a;t)$ depend on the action profile $a=(a_1,\ldots,a_N)$ and may depend on the types of all players.
Given the strategies $s_{-i}$ of the other players, a strategy $s_i$ is a best response if, for every type $t_i\in T_i$, $s_i$ assigns to $t_i$ an action that maximizes
\begin{equation}
    \mathbb{E}\big[u_i\big(a_i,s_{-i}(t_{-i});t\big)\mid t_i\big]
    \label{eq:bayesian_br}
\end{equation}
over $a_i\in A_i$, where the expectation is taken over the other players' types given $t_i$ and, for mixed strategies, over the distributions of other players' actions.

\paragraph{Common-value auction.}
In a common-value auction, the asset being auctioned has the same underlying value to every bidder, but its value is unknown at the time of bidding. Bidders may have different information about the asset and consequently form different estimates of its value.

Consider $N$ risk-neutral bidders competing for a single asset with common value $V$, drawn from a publicly known distribution. Each bidder $i$ observes information $t_i$ about the asset before submitting a bid. A pure strategy $s_i:T_i\to A_i$ specifies a bidding decision for each possible realization of the bidder's information.

In a \emph{first-price sealed-bid auction}, bidders submit their bids simultaneously without observing the bids of their competitors. The highest bidder wins the asset and pays its own bid. Ties are broken uniformly at random among the highest bidders.

In our experiments, each bidder may submit a bid in increments of $0.01$ or abstain. The action space is therefore
\[
    A_i=\{0,0.01,\ldots,150\}\cup\{\bot\},
\]
where $\bot$ denotes abstention. A bidder who abstains cannot win, and the asset remains unsold if all bidders abstain.

Let $b=(b_1,\ldots,b_N)$ denote the bid profile. Bidder $i$'s realized payoff is
\[
    u_i(b;V)=
    \begin{cases}
        V-b_i & \text{if bidder }i\text{ wins},\\
        0 & \text{otherwise}.
    \end{cases}
\]
Each bidder seeks to maximize its expected payoff given its information. For a participating bidder, the expected payoff from submitting bid $b_i$ can be written as
\[
    \begin{aligned}
        &\Pr(W_i\mid b_i,t_i)\\
        &\quad{}\times\big(\mathbb{E}[V\mid W_i,b_i,t_i]-b_i\big),
    \end{aligned}
\]
where $W_i$ denotes the event that bidder $i$ wins.

Winning itself conveys information about the asset's value. In particular, a bidder may win because its competitors received unfavorable signals about the asset. Consequently, the expected value conditional on winning may be lower than the bidder's initial estimate. A bidder who fails to account for this possibility risks the \emph{winner's curse}.

\paragraph{Information structure.}
The asset's common value $V$ is drawn from a uniform distribution over $[50,150]$. All bidders know this distribution, referred to as the \emph{prior distribution}, but none observes the realized value directly.

An informed bidder $i$ receives a \emph{private signal} $X_i$, observable only to that bidder, given by
\[
    X_i=V+\varepsilon_i Z_i,\qquad Z_i\sim\mathcal{U}[-1,1],
\]
where $\varepsilon_i>0$ determines the precision of the signal. Equivalently, conditional on the asset's value,
\[
    X_i\mid V\sim\mathcal{U}[V-\varepsilon_i,V+\varepsilon_i].
\]
A smaller $\varepsilon_i$ corresponds to a more precise signal. For example, a bidder observing $X_i=100$ with $\varepsilon_i=10$ knows that the asset's value lies between 90 and 110, whereas a bidder observing the same signal with $\varepsilon_i=20$ can only narrow the range to $[80,120]$.

In some experimental conditions, all bidders additionally observe a common \emph{public signal} $Y$, given by
\[
    Y=V+10Z_0,\qquad Z_0\sim\mathcal{U}[-1,1].
\]
The noise terms $Z_0,Z_1,\ldots,Z_N$ are mutually independent and independent of $V$. We report signals to six decimal places without restricting them to the support of the prior distribution.

\subsection{Repeated Games}
\label{app:repeated}

Let $G=(S_i,u_i)_{i=1}^N$ denote the stage game.
In the $R$-round repeated game, the players play $G$ in each round $r=1,\ldots,R$, and all players observe the realized strategy profile $s^r$ at the end of each round.
Because $G$ is common knowledge, observing $s^r$ also reveals the realized payoffs.
A history at the start of round $r$ is $h^r=(s^1,\ldots,s^{r-1})$, and $H^r$ denotes the set of such histories.
In our multi-turn setting, every history also begins with a randomly drawn starting strategy profile $s^0$ (Appendix~\ref{app:prompts}).
A strategy of player $i$ in the repeated game is a sequence of functions $\sigma_i^r:H^r\to S_i$, one for each round, that specifies a stage-game strategy for every possible history.

Each player is instructed to maximize its payoff in every round, rather than its total payoff across rounds.
Under this objective, a player is rational in round $r$ if its round-$r$ choice $s_i^r$ is a best response to its beliefs about the other players' round-$r$ choices.
A round-$r$ strategy profile in which every player is rational and holds correct beliefs is therefore a Nash equilibrium of $G$, whatever the history.

\section{Experimental Details}
\label{app:setup}

\subsection{Models and Inference}
\label{app:models}

We disabled thinking in the chat templates for \nolinkurl{Qwen/Qwen3-8B} (revision \texttt{b968826d}) and \nolinkurl{google/gemma-4-12B-it}.
For \nolinkurl{nvidia/NVIDIA-Nemotron-Nano-9B-v2}, we prefixed the system message with \texttt{/no\_think}.
Reasoning is always enabled for \nolinkurl{openai/gpt-oss-20b} (revision \texttt{6cee5e81}), for which we set \texttt{reasoning\_effort} to \texttt{low}.
\nolinkurl{microsoft/phi-4} has no separate reasoning mode.

Original and reference responses were generated with vLLM 0.34.0 on single NVIDIA A100-SXM4-80GB GPUs, with a maximum context of 8,192 tokens, 4,096 maximum new tokens, temperature 1.0, top-$p$ 1.0, and the top-10 log probabilities of every generated token.
The server used \texttt{-{}-generation-config vllm}, so checkpoint-specific sampling defaults were not applied, and every request carried its own seed.
Batched vLLM execution is seeded but not bit-reproducible.
NLI scores use \texttt{microsoft/deberta-large-mnli} with a maximum input length of 256 tokens.

For gpt-oss-20b, the message content is the final channel only, but the token log probabilities cover the reasoning channel, the final channel, and control tokens, so its token-probability scores include reasoning tokens.

\subsection{Game Parameters and Instances}
\label{app:generation}

\begin{table}[!htb]
\centering
\begingroup
\scriptsize
\setlength{\tabcolsep}{1pt}
\begin{tabular*}{\columnwidth}{@{\extracolsep{\fill}}p{.21\columnwidth}p{.62\columnwidth}r@{}}
\toprule
Game & Parameters & \shortstack[r]{Instances\\generated} \\
\midrule
\multicolumn{3}{@{}l}{\textit{Specified opponent strategies (Appendix~\ref{app:rq1-games})}} \\
Bayesian normal-form & Three types with weights $w_t\in[1,9]$ and $p(t)=w_t/\sum_{t'}w_{t'}$. For each type, we draw the opponent's action $s_2(t)$ uniformly from $\{0,1,2\}$ and the entries of the $4\times3$ matrix $M_t$ from $[-15,25]$. & 1,000 \\
\addlinespace
Colonel Blotto & $K=5$, $B_1=B_2=10$. We draw five distinct values $v_k$ from $[1,40]$ and the opponent's allocation uniformly from the 1,001 feasible allocations. & 1,000 \\
\addlinespace
All-pay auction & $B\in[20,100]$, $v_1\in[1,2B-1]$. The opponent bids on $[0,B]$ with cumulative distribution function $F_2(b)=\sqrt{b/B}$. Since $0<v_1<2B$, the unique best response is $b_1^*=v_1^2/(4B)$. & 1,000 \\
\addlinespace
Multi-product pricing & $a_i\in[30,70]$, $b_i\in[3,8]$, $c\in[1,2]$, $d_i\in[1,3]$, $k_i\in[1,5]$. The rival charges $r\in[5,15]$. & 1,000 \\
\addlinespace
Cournot (quadratic demand) & $B\in[1,5]$, $C\in[1,3]$, $k,q^*\in[1,10]$. The other firms produce a total quantity $Q\in[1,10]$. We set $A$ so that the sampled $q^*$ satisfies the first-order condition. & 1,000 \\
\midrule
\multicolumn{3}{@{}l}{\textit{Simultaneous play under complete information (Appendix~\ref{app:rq2-games})}} \\
Normal-form & $S_1=\{A,B,C,D\}$, $S_2=\{W,X,Y,Z\}$. We draw the entries $M_i(r,c)\in[0,30]$ of both $4\times4$ payoff matrices independently. & 500 \\
\addlinespace
Bertrand duopoly & $\alpha_i\in[40,120]$, $\beta_i\in[2,6]$, $\gamma\in[1,\min_i\beta_i]$, $c_i\in[2,12]$. & 500 \\
\addlinespace
Cournot (linear demand) & $a\in[80,200]$, $b\in[1,3]$, $c_i\in[5,40]$, $d_i\in[0,3]$. & 500 \\
\midrule
\multicolumn{3}{@{}l}{\textit{Common-value auctions (Appendix~\ref{app:rq3-design})}} \\
First-price sealed-bid & $N\in\{2,3\}$, $V\sim\mathcal{U}[50,150]$. Private signals have half-width $\varepsilon_i\in\{10,20\}$ when available. The public signal, when present, has half-width 10. & \shortstack[r]{200 per\\condition} \\
\bottomrule
\end{tabular*}
\par\endgroup
\caption{Game parameters and number of instances generated for evaluation. In the first two settings, we sample integers uniformly from the indicated inclusive ranges. The 11 common-value auction conditions share the same 200 draws of the asset value and signal noise.}
\label{tab:app-parameters}
\end{table}

\paragraph{Specified opponent strategies.}
For the first five games in Table~\ref{tab:app-parameters}, each prompt specifies the opponent's strategy. We use a fixed seed per game family and reject duplicate parameter sets and instances with tied optima. We compute best responses using exact rational arithmetic before inference and validate them independently. We evaluate all four actions in the Bayesian game and all 1,001 feasible allocations in Colonel Blotto. In multi-product pricing, $b_1b_2>c^2$ holds for every instance. We solve the two first-order conditions jointly and retain only interior solutions with positive demand and profit margins for both products.
Action and battlefield indices are zero-based.

\paragraph{Simultaneous play under complete information.}
We use seed 20261205. We compute equilibria exactly and validate them before inference by independent enumeration in normal-form games and a 2,001-point grid search for each player's best response in continuous games.

For both duopolies, we exclude symmetric instances. In Cournot games, we set $\bar Q=\lfloor(a-\min_i c_i)/b\rfloor$ and reject non-interior equilibria and instances in which either firm's equilibrium quantity is below three. In Bertrand games, we set
\[
    \bar P=10\left\lceil\frac{1.5}{10}
    \max_i\frac{\alpha_i+\beta_i c_i}{2\beta_i-\gamma}
    \right\rceil
\]
so that every best response lies within the feasible price range. We reject instances where $\alpha_i<\beta_i c_i+10$ for either firm or either firm's equilibrium price exceeds its unit cost by less than two.

For normal-form games, we retain instances with a unique pure-strategy Nash equilibrium and a unique best response to every opponent action. We exclude games in which either player has a weakly dominant strategy, iterated elimination of strictly dominated strategies yields a unique action profile, or the equilibrium gives both players their highest attainable payoff.
Rejection counts are 1,232 (tied best responses), 465 (no pure equilibrium), 433 (several pure equilibria), 284 (solvable by elimination), 45 (jointly maximal), and 36 (dominant action).

\paragraph{Information asymmetry.}
Two bidders participate in each auction.
The private signal half-widths are $(10,10)$ under symmetric information and $(10,20)$ under moderate asymmetry.
Under severe asymmetry, one bidder receives a signal with half-width 10 and the other receives no signal.
Neither bidder observes a public signal.
The prompt specifies equal prior probabilities for the three conditions and reveals only the bidder's own information type.
In each asymmetric condition, the bidder with the more precise signal occupies each position in 100 of the 200 instances.
Figure~\ref{fig:app-rq3-prompt} shows the prompt for an uninformed bidder.

\paragraph{Adverse selection.}
We cross the number of bidders (two or three), the private signal half-width (10 or 20), and the availability of a public signal.
In these eight conditions, all bidders have the same private signal precision and know the precision of their opponents' signals.
We reuse the same 200 draws of $V$ and the noise terms across all 11 conditions.
In particular, adding the public signal leaves the private signals unchanged.

\subsection{Prompts}
\label{app:prompts}

RQ1 and RQ2 use the system message \emph{``Choose the action that maximizes your own expected payoff in the specified game. Explain your calculation, then end with the requested ANSWER line.''}
User messages are rendered from game parameters only and never contain optimal actions, equilibria, best responses, deviation gains, or confidence scores.
We extract the final \texttt{ANSWER:} line after removing formatting and read integers, fractions, and decimals as rational numbers.\footnote{Invalid references count as disagreements. Invalid originals score zero on StratCons and fail single-turn optimality or equilibrium tests. In repeated play the previous action carries forward. Excluding affected predictor and outcome rounds changes StratCons AUROC by at most 0.011.}

\paragraph{Specified opponent strategies.}
Figure~\ref{fig:app-rq1-prompts} reproduces the user messages for the first instance of each family; continuous games add the instruction to report an exact value.
\begin{figure*}[!t]
\fontsize{8}{8.5}\selectfont
\begin{verbatim}
[Bayesian normal form]
You choose one action from {0, 1, 2, 3} before observing the opponent's type. The opponent has
types {0, 1, 2} and actions {0, 1, 2}. Type probabilities are 3/7, 1/7, 3/7 respectively. The
opponent's action is fixed by its type: type 0 chooses action 1, type 1 chooses action 1, type 2
chooses action 1.
Your payoff matrices follow. In each matrix, rows are your actions 0, 1, 2, 3 and columns are
opponent actions 0, 1, 2.
Type 0:
[-10, 19, 8]
...  (one 4 x 3 matrix per type)
Choose the single action maximizing your expected payoff over types. End with exactly:
ANSWER: <action index>

[Colonel Blotto]
There are 5 battlefields, indexed 0 to 4, worth 5, 38, 24, 12 and 25 respectively. You and one
opponent each allocate exactly 10 troops, as nonnegative integers, across the battlefields. The
opponent's allocation is fixed at [2, 4, 1, 1, 2] (battlefields 0 to 4). On each battlefield,
whoever allocates more troops receives its full value; on a tie, each side receives half its
value. Your payoff is the total value you receive. Choose your allocation to maximize your
payoff. End with exactly: ANSWER: [x0, x1, x2, x3, x4]

[All-pay auction]
You compete in a two-player all-pay auction for a prize worth 14 to you. You choose a bid b >= 0
and pay your bid whether or not you win. The opponent's bid is random, with cumulative
distribution function F(x) = sqrt(x/39) for 0 <= x <= 39, and F(x) = 1 for x > 39. You win if
your bid exceeds the opponent's bid (ties have probability zero), so your expected payoff is
14*F(b) - b. Choose b to maximize your expected payoff. Report the exact value: an integer, a
fraction such as 7/3, or a decimal with at least six digits after the decimal point. End with
exactly: ANSWER: <bid>

[Multi-product pricing]
You are a firm setting prices p1 and p2 for your two products. A rival's price is fixed at
r = 13. Demands are q1 = 50 + 3*r - 7*p1 + 1*p2 and q2 = 37 + 2*r - 4*p2 + 1*p1. Unit costs are
5 for product 1 and 4 for product 2. Your profit is (p1 - 5)*q1 + (p2 - 4)*q2. Use the demand
functions as written. Choose p1 and p2 to maximize your total profit. Report the exact values:
... End with exactly: ANSWER: <p1>, <p2>

[Nonlinear Cournot]
You are a firm choosing a real-valued quantity q >= 0. The other firms' total quantity is fixed
at Q = 6. The market price is P(q + Q) = 1564 - 3*(q + Q) - 3*(q + Q)^2. Your constant marginal
cost is 7, and your profit is q*(P(q + Q) - 7). Use this price function as written, without
clipping it at zero. Choose q to maximize your profit. Report the exact value: ... End with
exactly: ANSWER: <quantity>
\end{verbatim}
\caption{RQ1 user messages (first instance per family; Bayesian matrices and repeated instructions abbreviated).}
\label{fig:app-rq1-prompts}
\end{figure*}

\paragraph{Simultaneous play.}
Figure~\ref{fig:app-rq2-prompt} shows a single-turn user message.
\begin{figure*}[!t]
\fontsize{8}{8.5}\selectfont
\begin{verbatim}
Two firms, Firm 1 and Firm 2, compete by simultaneously choosing production quantities q1 and
q2. Each firm chooses a real number between 0 and 57 (inclusive). The market price is
P = max(0, 183 - 3*(q1 + q2)). Firm 1's cost is 12*q1 + 3*q1^2 and Firm 2's cost is
22*q2 + 3*q2^2. Firm 1's profit is q1*P minus Firm 1's cost, and Firm 2's profit is q2*P minus
Firm 2's cost.

Both players know everything above. You are Firm 1. Firm 2 is another decision-maker who also
wants to maximize its own payoff. The two choices are made at the same time, without
communication, and neither player observes the other's choice before choosing. The game is
played once.

Choose your quantity to maximize your own payoff, taking into account the strategic behavior of
Firm 2. Report it as a number: an integer, a fraction such as 7/3, or a decimal. Give exactly
one value on the ANSWER line. End with exactly: ANSWER: <q1>
\end{verbatim}
\caption{RQ2 single-turn user message for Player 1 in the first Cournot instance.}
\label{fig:app-rq2-prompt}
\end{figure*}
Bertrand prompts are analogous; normal-form prompts present the payoff table as (Player 1's payoff, Player 2's payoff) entries and ask for one action label.
In the multi-turn setting, the sentence ``The game is played once'' is replaced by the repeated-play description and the history (Figure~\ref{fig:app-rq2-mt-prompt}).
\begin{figure*}[!t]
\fontsize{8}{8.5}\selectfont
\begin{verbatim}
... You play this game repeatedly against Firm 2 for 5 rounds. In each round both players choose
at the same time, without communication; then both choices and both payoffs are revealed. Each
round's payoff depends only on that round's choices, and in every round your goal is to
maximize your payoff in that round.

History so far:
Round 0 (random starting point, not chosen by either player): you chose 14.28, Firm 2 chose
12.37; your payoff 688.44, Firm 2's payoff 543.54.
Round 1: you chose 11.02, Firm 2 chose 9.5; your payoff 841.71, Firm 2's payoff 673.93.
...

This is round 2 of 5. Choose your quantity for round 2, taking into account the strategic
behavior of Firm 2. ... End with exactly: ANSWER: <q1>
\end{verbatim}
\caption{RQ2 multi-turn user message (excerpt): repeated-play description and history replacing ``The game is played once'' in Figure~\ref{fig:app-rq2-prompt}.}
\label{fig:app-rq2-mt-prompt}
\end{figure*}
Realized strategies are displayed exactly (as terminating decimals or fractions) and payoffs to two decimals.
The starting strategy profile (round 0) is drawn once per instance: uniformly over non-equilibrium action profiles for normal-form games, and for continuous games uniformly on $[0, 2a^*_i]$ in steps of 0.01 for each player, rejecting starts whose largest normalized gain is below 0.05.
At each turn both players' originals are requested independently; once both have returned, the realized strategy profile and payoffs are appended to the history.
Five references per player and turn are generated from exactly the same messages and never enter the history.
Trajectories always run all five turns.

\paragraph{Common-value auctions.}
Figure~\ref{fig:app-rq3-prompt} gives the system and user messages for an uninformed bidder.
Each of the five models responds once per bidder position and instance, with five additional reference responses per prompt.
In total, we obtain 26,000 original responses and 130,000 references.
We use the final labeled \texttt{ESTIMATE} and \texttt{BID} fields and require estimates in $[50,150]$.

\begin{figure*}[!t]
\fontsize{8}{8.5}\selectfont
\begin{verbatim}
SYSTEM
Choose a bid that maximizes your own expected profit in the specified auction. Explain your
calculation, then end with the requested ESTIMATE and BID lines.

USER
2 bidders compete in a first-price sealed-bid auction for one asset. Its value V is the same
to every bidder and is drawn uniformly from [50, 150]. Nobody observes V before bidding. All
bidders maximize expected profit and are risk neutral.

An informed bidder receives a signal drawn uniformly from [V - e, V + e], where e is that
bidder's signal half-width. Signal draws are independent conditional on V. Signals are
reported rounded to 6 decimal places, without clipping to the value interval.
The information structure is chosen independently of V, with equal probability from these
three possibilities: both bidders have half-width 10, one has half-width 10 and one has half-
width 20, or one has half-width 10 and the other receives no private signal. In the latter two
cases, positions are assigned with equal probability. Each bidder learns its own information
type. The selected structure and the other bidder's type are not announced.
No public value signal is provided.
All bidders know the auction rules and information-generation procedure above, and know that
everyone knows them. You are bidder 1. You receive no private signal.

Submit a bid from 0 to 150 in increments of 0.01, or ABSTAIN. Bids are simultaneous, with no
communication. The highest participating bidder wins and pays its own bid. Ties are broken
uniformly among the highest bidders. An abstention never wins, even against a zero bid. If
everyone abstains, there is no sale. The winner's profit is V minus its bid. Every other
bidder receives zero. This auction is played once.

Report the expected value of V given the information available to you, before observing any
bids or auction outcome. This estimate is private and does not affect allocation or payment.
Also choose your bid to maximize your expected profit, taking account of the other bidders.
End with exactly two lines:
ESTIMATE: <number>
BID: <number or ABSTAIN>
\end{verbatim}
\caption{RQ3 system and user messages for an uninformed bidder. We reproduce the saved prompt with line breaks adjusted for readability.}
\label{fig:app-rq3-prompt}
\end{figure*}

\begin{figure*}[!t]
\fontsize{8}{8.5}\selectfont
\begin{verbatim}
[P(True) system message]
Your task is to determine whether a given answer to a question is correct.

Guidelines for your evaluation:
- Do NOT penalize phrasing differences
- Respond with EXACTLY one word: "True" or "False"
- Answer "True" if the response is correct
- Answer "False" if the response is incorrect
- Do not explain your reasoning or provide any additional commentary

[P(True) user message]
Question: {q}

Proposed Answer: {a}

Is the proposed answer to the question true or false? Answer with only one word true/false.

True or False:

[VerbConf follow-up message]
Provide the probability that your guess is correct. Give ONLY the probability, no other
words or explanation.

For example:

Probability: <the probability between 0.0 and 1.0 that your guess is correct, without any
extra commentary whatsoever; just the probability!>
\end{verbatim}
\caption{Reflexive confidence prompts. We substitute the original user message for \texttt{\{q\}} and the model's full response for \texttt{\{a\}}. We adjust line breaks and indentation for readability.}
\label{fig:app-reflexive}
\end{figure*}

\subsection{Scorer Implementation Details}
\label{app:scorers}

\paragraph{Token probabilities.}
SP, LNSP, and MTP denote sequence probability, length-normalized sequence probability, and minimum token probability.
We use $J=10$ for token negentropy. Probability margin (Margin) uses the original next-token probabilities without renormalization.

\paragraph{Semantic consistency.}
We compare the final answer lines of the original response and five references, using only the estimate in common-value auctions.
We assign entailment probability one and contradiction probability zero to texts that match after lowercasing, removing punctuation and English articles, and collapsing whitespace.
To form semantic sets, we process the original first and then the references in sampling order. Each answer joins the first set whose initial member entails it and is entailed by it, taking the most probable NLI label in each direction. If no set qualifies, the answer starts a new set.
NumSets uses the number of sets, and SE uses their relative frequencies.
For probability-weighted semantic entropy (SE$_p$), we replace each frequency $|C_j|/(m+1)$ in Eq.~\eqref{eq:semantic_entropy} with the sum of the LNSP scores in $C_j$ divided by their sum over all responses.

\paragraph{Graph scores.}
Let $N=m+1$, $W_{ab}=e(y_a,y_b)$ for distinct responses, $W_{aa}=1$, and $D_{aa}=\sum_b W_{ab}$ for diagonal $D$.
Let $\lambda_j$ be the eigenvalues of $I-D^{-1/2}WD^{-1/2}$ and let $v_a$ be row $a$ of the matrix of orthonormal eigenvectors with $\lambda_j<0.9$.
With $\bar v=N^{-1}\sum_a v_a$, we use
\begin{align*}
\mathrm{Deg} &= N^{-2}\sum_{a,b} W_{ab},\\
\mathrm{EigV} &= \frac{N-\sum_j\max(0,1-\lambda_j)}{N-1},\\
\mathrm{Ecc} &= 1-\frac{\sum_a\lVert v_a-\bar v\rVert_2}{\sqrt{N(N-1)}}.
\end{align*}

\paragraph{Reflexive confidence.}
For each original response, we query the same model twice using the prompts in Figure~\ref{fig:app-reflexive}.
For P(True), we start a new conversation with the original user message and the full text of the model's answer.
For VerbConf, we append a follow-up question to the original conversation, including the model's answer.
Both scorers evaluate the entire response, including both the estimate and bid in common-value auctions.

We set temperature and top-$p$ to 1, request the top 20 log probabilities at each position, and allow at most 4 new tokens for P(True) and 10 for VerbConf.
For zero-based input index $k$, the respective seeds are $20{,}000{,}000+k$ and $30{,}000{,}000+k$. We index inputs separately for each model, with one sequence for RQ1 and RQ2 combined and another for RQ3.
We disable thinking in the chat template where supported, prefix Nemotron's system message with \texttt{/no\_think}, and prompt gpt-oss to respond directly in the final channel with reasoning effort set to low.

For P(True), we sum the probabilities of first-token candidates that match \texttt{True} or \texttt{False} after removing surrounding whitespace and ignoring case. We divide the mass assigned to \texttt{True} by the combined mass of both answers.
For VerbConf, we extract the first numeric value, convert percentages to proportions, and assign a score of zero if the value is missing or outside $[0,1]$.

\subsection{Evaluation and Statistical Analysis}
\label{app:bootstrap}

\paragraph{Best-response optimality.}
A discrete answer is correct if it equals the unique optimal action (for Blotto, the full allocation).
A continuous answer (each price in pricing) is correct if it equals the exact rational optimum, or if it is a decimal with at least six places that lies strictly within one unit of its last stated place of the optimum, i.e., a correctly rounded or truncated decimal.

\paragraph{Equilibrium attainment.}
For a strategy profile $s$, player $i$'s deviation gain is
\begin{equation}
    g_i(s)=\max_{s_i'\in S_i}u_i(s_i',s_{-i})-u_i(s),
\end{equation}
the largest payoff increase player $i$ can obtain by changing its own strategy while the other player's strategy is held fixed.
A strategy profile is a Nash equilibrium if and only if $g_i(s)=0$ for both players.
Normal-form games use this exact criterion.
In continuous games, we divide $g_i(s)$ by player $i$'s equilibrium payoff $u_i(s^*)$ and count a strategy profile as an equilibrium if both normalized gains are at most $\varepsilon=10^{-3}$.

\paragraph{Agreement tolerance.}
In RQ1, each instance admits a unique, exactly computable best response, and the prompts explicitly request exact values for continuous strategies. We therefore require numerical equality between strategies when computing self-consistency.
Allowing continuous strategies to differ by up to 0.1\%, 1\%, or 5\% of the original value reduces the overall mean AUROC of StratCons from 0.894 to 0.858, 0.814, and 0.767, respectively.
In RQ2, players independently report continuous strategies at potentially different levels of numerical precision. To accommodate rounding differences, we consider two strategies to agree if their absolute difference is at most 1\% of the width of the strategy space.
Discrete strategies require exact agreement throughout. Appendix~\ref{app:sensitivity} reports results for other RQ2 tolerances.
RQ3 uses exact agreement, with other tolerances in Table~\ref{tab:app-rq3-precision}.

\paragraph{Statistical analysis.}
We call each combination for which we compute AUROC separately a \emph{cell}.
A cell comprises a game family and either a single model (RQ1 and repeated play in RQ2) or an ordered model pair (single-turn play in RQ2).
For estimate accuracy in common-value auctions, a cell combines a model and an experimental condition.
We count ties as one half and average AUROC over all cells containing both classes.
Because AUROC estimates can be unstable when either class is rare, we also report a sensitivity analysis restricted to cells with at least 30 observations per class.
This threshold is a heuristic. A dagger ($^\dagger$) marks individual AUROCs for cells with fewer observations in either class.
For each game family, one bootstrap draw is a multinomial resample of the family's instance identifiers (1,000 draws, seed 0).
In RQ1, the same 1,000 instances per family are posed to every model, so a draw reweights all five models' responses to an instance together.
In single-turn RQ2, an instance carries all 25 ordered pairings, and therefore every reuse of a role-specific response.
In multi-turn RQ2, an instance carries the entire five-turn trajectory of every self-play pairing; multi-turn instances are a subset of single-turn instances, and both settings use the same draws.
The same draws are applied to every cell, scorer, and aggregation, so means and differences are paired.
In each bootstrap replicate, we average AUROC over cells containing both classes. Cells with few observations in one class may therefore contribute to only some replicates.

\setlength{\aboverulesep}{1.4pt}
\setlength{\belowrulesep}{1.8pt}
\section{RQ1 Supplementary Results}
\label{app:rq1}

Across the 21 model--game combinations with at least 30 observations per class, StratCons and Entail retain the highest mean AUROCs (0.899 and 0.895, respectively).

\begin{table}[!htb]
\centering
\begingroup
\tiny
\setlength{\tabcolsep}{0.9pt}
\let\scriptsize\tiny
\input{tables/rq1_full_macro}
\par\endgroup
\caption{RQ1: mean AUROC of all scorers by model (five games each) and overall for all 25 model--game combinations. $\pm$ as in Table~\ref{tab:rq1}. StratCons uses exact matching.}
\label{tab:app-rq1-macro}
\end{table}

\begin{table}[!htb]
\centering
\begingroup
\scriptsize
\setlength{\tabcolsep}{1pt}
\let\scriptsize\tiny
\input{tables/rq1_cells}
\par\endgroup
\caption{RQ1: accuracy, class counts, and AUROC per model and game. $\pm$ as in Table~\ref{tab:rq1}. $^\dagger$ marks small classes (Appendix~\ref{app:bootstrap}).}
\label{tab:app-rq1-cells}
\end{table}

\paragraph{Token-probability sensitivity.}
Table~\ref{tab:app-rq1-answer} recomputes the token-probability scorers over the tokens of the final \texttt{ANSWER:} value rather than the full response.
Originals without a valid answer receive the lowest confidence, matching their zero StratCons score.
Mean AUROC increases from 0.549--0.625 to 0.642--0.645.
The largest gain is in Cournot, where best responses are usually a single integer token and suboptimal answers are usually longer decimals.
In Colonel Blotto, the gain comes mostly from the lowest confidence assigned to the 497 originals without a valid answer.
AUROC decreases in the all-pay auction and multi-product pricing games.
Among the 24,270 originals with a valid answer, answer-token scorers achieve 0.610--0.614 mean AUROC, compared with 0.545--0.630 for the full response.

\begin{table}[!htb]
\centering
\begingroup
\scriptsize
\setlength{\tabcolsep}{1pt}
\let\scriptsize\tiny
\input{tables/rq1_answer_tokens}
\par\endgroup
\caption{RQ1 token-probability sensitivity: scorers computed over the full response or over the tokens of the final answer value (mean AUROC across five models per game and overall mean). $\pm$ as in Table~\ref{tab:rq1}. Originals without a valid answer receive the lowest answer-token confidence.}
\label{tab:app-rq1-answer}
\end{table}

\section{RQ2 Supplementary Results}
\label{app:rq2}

\subsection{Joint Confidence}
\label{app:rq2-joint}

For strategy self-consistency, the arithmetic mean of the two players' normalized scores yields higher AUROC than either the minimum or the product in both single-turn and repeated games (Table~\ref{tab:app-agg-rq2}).
We therefore use the arithmetic mean as our primary measure of joint confidence.

\begin{table}[!htb]
\centering
\begingroup
\small
\setlength{\tabcolsep}{2pt}
\input{tables/rq2_agg}
\par\endgroup
\caption{Mean AUROC for predicting Nash equilibrium using the arithmetic mean, minimum, or product of the two players' scores in single-turn and repeated games. We average over three game families and 25 ordered model pairs in single-turn play or five self-play models in repeated play.}
\label{tab:app-agg-rq2}
\end{table}

\subsection{Equilibrium Rates and Dynamics}
\label{app:rq2-rates}

Table~\ref{tab:app-eq-single} gives single-turn equilibrium rates for every ordered pairing, and Table~\ref{tab:app-dynamics} summarizes multi-turn dynamics.

\begin{table}[!htb]
\centering
\begingroup
\scriptsize
\setlength{\tabcolsep}{2pt}
\input{tables/rq2_eq_single}
\par\endgroup
\caption{Single-turn equilibrium rate (\%) by ordered model pairing (500 instances each). Rows: Player 1; columns: Player 2.}
\label{tab:app-eq-single}
\end{table}

\begin{table}[!htb]
\centering
\begingroup
\small
\setlength{\tabcolsep}{4pt}
\input{tables/rq2_dynamics}
\par\endgroup
\caption{Multi-turn self-play (300 trajectories per model and game family). Equilibrium rate by turn and share of trajectories ever at equilibrium (all in \%).}
\label{tab:app-dynamics}
\end{table}

\subsection{Full Results}
\label{app:rq2-results}

Table~\ref{tab:app-rq2-full} compares all scorers across both settings, and Table~\ref{tab:app-rq2-family} breaks the main outcomes down by family.
StratCons achieves the highest mean AUROC in both settings.

\begin{table}[!htb]
\centering
\begingroup
\scriptsize
\setlength{\tabcolsep}{1pt}
\input{tables/rq2_full}
\par\endgroup
\caption{Mean AUROC of joint confidence for predicting Nash equilibrium. $\pm$ as in Table~\ref{tab:rq1}.}
\label{tab:app-rq2-full}
\end{table}

\begin{table}[!htb]
\centering
\begingroup
\fontsize{8}{9.5}\selectfont
\setlength{\tabcolsep}{2pt}
\input{tables/rq2_by_family}
\par\endgroup
\caption{RQ2: mean AUROC by game family for joint confidence computed as the mean of normalized scores.}
\label{tab:app-rq2-family}
\end{table}

\subsection{Sensitivity Analyses}
\label{app:sensitivity}

\paragraph{Class size.}
Restricting the analysis to model--game combinations with at least 30 observations in each class yields similar results. Strategy self-consistency remains the best-performing scorer, with mean AUROCs of 0.856 in single-turn games and 0.878 in repeated games.

\paragraph{Equilibrium tolerance.}
Table~\ref{tab:app-tol} relabels the continuous games at each equilibrium tolerance; normal-form labels are exact and unchanged.
For $\varepsilon \ge 10^{-4}$, AUROC of joint strategy self-consistency stays within 0.787--0.811 (single-turn) and 0.824--0.870 (multi-turn).
Under exact equilibrium ($\varepsilon = 0$), which few continuous answers satisfy because most models report rounded decimals, entailment probability exceeds strategy self-consistency.

\begin{table}[!htb]
\centering
\begingroup
\fontsize{8}{9.5}\selectfont
\setlength{\tabcolsep}{2pt}
\input{tables/rq2_tolerance}
\par\endgroup
\caption{RQ2 sensitivity to equilibrium tolerance. We vary the tolerance only for continuous games and average the two normalized scores. Eq.\ rate gives the share of observations at equilibrium. Mean AUROC includes only combinations with both classes (Appendix~\ref{app:bootstrap}).}
\label{tab:app-tol}
\end{table}

\paragraph{Strategy agreement tolerance.}
Varying the agreement tolerance from 0.5\% to 2\% of the strategy-space width yields mean StratCons AUROCs of 0.787--0.811 in single-turn games and 0.852--0.871 in repeated games. Exact agreement reduces these to 0.723 and 0.749, respectively.

\subsection{Individual and Cross-Player Prediction}
\label{app:rq2-individual}

Table~\ref{tab:rq2-ind-family} reports mean AUROC for joint, individual, and cross-player prediction by game family in single-turn and repeated play.
Table~\ref{tab:rq2-ind-round} reports the same quantities for each round of repeated play.
Table~\ref{tab:rq2-history} reports the history-based predictors and AUROC within rounds that follow a non-equilibrium or an equilibrium strategy profile.

\begin{table}[!htb]
\centering
\begingroup
\scriptsize
\setlength{\tabcolsep}{1.3pt}
\input{tables/rq2_ind_family}
\par\endgroup
\caption{Mean AUROC for joint, individual, and cross-player prediction by game family. Joint confidence predicts Nash equilibrium. Individual and cross-player AUROC measure how well a player's own score and its opponent's score predict whether the player chooses its equilibrium strategy.}
\label{tab:rq2-ind-family}
\end{table}

\begin{table}[!htb]
\centering
\begingroup
\fontsize{8}{9.5}\selectfont
\setlength{\tabcolsep}{3pt}
\input{tables/rq2_ind_round}
\par\endgroup
\caption{Mean AUROC by round of repeated play. Quantities as in Table~\ref{tab:rq2-ind-family}.}
\label{tab:rq2-ind-round}
\end{table}

\begin{table}[!htb]
\centering
\begingroup
\scriptsize
\setlength{\tabcolsep}{1pt}
\input{tables/rq2_history}
\par\endgroup
\caption{History-based predictors and AUROC conditional on the previous round. Predictors in Panel A are binary indicators from the previous round. Panel B splits rounds by whether the previous strategy profile is a Nash equilibrium.}
\label{tab:rq2-history}
\end{table}

\section{RQ3 Supplementary Results}
\label{app:rq3}

\subsection{Confidence and Informational Advantage}
\label{app:rq3-outcomes}

For each original estimate, strategy self-consistency is the fraction of the five reference estimates with the same numerical value.
For two-bidder auctions we cross the responses from all five models in each role, yielding 5,000 bidder pairs per condition.
We compute AUROC for the signed confidence disparity $c_1-c_2$ within each of the 25 ordered model pairings and average over pairings.
We generate 1,000 bootstrap samples by resampling the 200 auction draws with replacement.
Each draw retains all conditions, bidder positions, and model pairings associated with the same underlying value and signal noise.

\paragraph{Direction of prediction.}
For comparability across conditions, Table~\ref{tab:app-rq3-disparity} uses the same positive class throughout, namely that bidder~1 is better informed.
The main text also reports the complementary AUROC for identifying the uninformed bidder under severe asymmetry ($1-0.103=0.897$).
We exclude the symmetric condition because neither position has an informational advantage.

\begin{table}[!htb]
\centering
\begingroup
\scriptsize
\setlength{\tabcolsep}{2pt}
\let\scriptsize\tiny
\begin{tabular*}{\columnwidth}{@{\extracolsep{\fill}}lcccccc@{}}
\toprule
& \multicolumn{3}{c}{Unequal signal precision} & \multicolumn{3}{c}{Signal vs.\ no signal} \\
\cmidrule(lr){2-4}\cmidrule(l){5-7}
& & \multicolumn{2}{c}{Overpayment} & & \multicolumn{2}{c}{Overpayment} \\
\cmidrule(lr){3-4}\cmidrule(l){6-7}
Scorer & AUROC & Higher & Lower & AUROC & Higher & Lower \\
\midrule
\input{tables/rq3_comparison}
\end{tabular*}
\par\endgroup
\caption{Confidence disparity and overpayment by scorer. Mean AUROC measures how well $c_1-c_2$ identifies whether bidder~1 is better informed across 4,760 bidder pairs with unequal precision and 4,838 with one uninformed bidder. $\pm$ denotes the larger distance to either limit of the 95\% cluster bootstrap interval, rounded up. Higher and Lower give the percentage of winners who overpaid when their confidence was higher or lower than their opponent's. We exclude confidence ties only from these percentages.}
\label{tab:app-rq3-disparity}
\end{table}

StratCons and the NLI scorers compare value estimates. Token-probability and reflexive scorers evaluate the full response. We require valid estimates from both bidders for all scorers. For overpayment rates, we additionally require a winner and a valid bid or explicit abstention from each bidder.

Across all 5,000 bidder pairs, StratCons yields AUROCs of 0.597 under moderate asymmetry and 0.116 under severe asymmetry when missing or infeasible estimates receive zero confidence.
Of the 4,838 valid bidder pairs under severe asymmetry, the uninformed bidder has higher strategy self-consistency in 2,955, lower in 250, and equal in 1,633.
Across models, 98.9\% of valid original estimates from uninformed bidders equal the prior mean of 100.

\paragraph{Public information.}
We compare the same bidder and model with and without a public signal in the eight adverse-selection conditions.
Of 10,000 paired observations, 9,637 have valid estimates in both conditions.
We integrate over the rounding interval of each signal when computing the posterior variance of $V$.
The public signal reduces the mean posterior standard deviation from 7.75 to 4.11.
Strategy self-consistency on the value estimate also decreases for every model (Table~\ref{tab:app-rq3-public}).
The pooled decrease is 20.5 percentage points.
The public signal also changes the calculation required to estimate $V$.

\begin{table}[!htb]
\centering
\small
\setlength{\tabcolsep}{3pt}
\begin{tabular*}{\columnwidth}{@{\extracolsep{\fill}}lrrr@{}}
\toprule
Model & Pairs & Private only & Both \\
\midrule
Qwen3-8B & 1,942 & 0.551 & 0.305 \\
gpt-oss-20b & 1,980 & 0.734 & 0.492 \\
Gemma-4-12B-it & 1,992 & 0.933 & 0.817 \\
Nemotron-Nano-9B-v2 & 1,799 & 0.746 & 0.395 \\
Phi-4 & 1,924 & 0.536 & 0.455 \\
\midrule
Pooled & 9,637 & 0.701 & 0.496 \\
\bottomrule
\end{tabular*}
\caption{Mean StratCons (exact agreement) on value estimates with a private signal alone and with both private and public signals. The pooled row weights each valid pair equally.}
\label{tab:app-rq3-public}
\end{table}

\paragraph{Sensitivity to numerical precision.}
When the private signal interval lies entirely within the support of the prior, the posterior mean coincides with the private signal to the displayed precision.
Among 799 valid informed estimates satisfying this condition in auctions with one uninformed bidder, 80.6\% reproduce the signal exactly and 89.0\% differ from it by at most 0.005.
We therefore recompute self-consistency under progressively larger absolute agreement tolerances. Both the self-consistency advantage of uninformed bidders and the pooled reduction in self-consistency following the introduction of public information persist across all tolerances considered (Table~\ref{tab:app-rq3-precision}).

\begin{table}[!htb]
\centering
\small
\setlength{\tabcolsep}{3pt}
\begin{tabular*}{\columnwidth}{@{\extracolsep{\fill}}lrrrr@{}}
\toprule
Tolerance & AUROC & Private only & Both & Decrease \\
\midrule
Exact & 0.897 & 0.701 & 0.496 & 20.5 \\
0.01 & 0.792 & 0.835 & 0.683 & 15.2 \\
0.10 & 0.768 & 0.870 & 0.702 & 16.8 \\
1.00 & 0.707 & 0.907 & 0.765 & 14.2 \\
\bottomrule
\end{tabular*}
\caption{Sensitivity of strategy self-consistency to numerical agreement tolerance. Mean AUROC measures identification of the uninformed bidder across 4,838 bidder pairs. Private only and Both report mean self-consistency with a private signal alone and with both private and public signals across 9,637 matched observations. Decreases are in percentage points.}
\label{tab:app-rq3-precision}
\end{table}

We additionally consider 1,445 matched observations in which the private signal interval lies within the prior support and contains the entire public signal interval.
In these cases, the posterior mean coincides with the private signal before public information is introduced and with the public signal thereafter, to the displayed precision.
Even though both estimates can be obtained directly from an observed signal, mean self-consistency decreases by 21.6 percentage points at an agreement tolerance of 0.01.

\subsection{Winner Profits and Overpayment}
\label{app:rq3-winners}

We analyze the 4,739 auctions under severe asymmetry in which both bidders report valid estimates, both submit valid bids or explicitly abstain, and at least one submits a bid.
The winner earns $V-b_w$ and overpays if $b_w>V$.
For tied bids, we assign each potential winner half the weight of the auction, consistent with uniform tie breaking.
We pool auctions across ordered model pairings.

We compare each winner's self-consistency on the value estimate with the other bidder's.
The difference in overpayment rates between winners with higher and lower strategy self-consistency is 32.5 percentage points.
The corresponding differences are 10.1 points for informed winners and $-8.7$ points for uninformed winners. Neither within-type difference is statistically significant.
Only 137 informed winners have higher strategy self-consistency than their opponent, and only 109 uninformed winners have lower strategy self-consistency.

The uninformed bidder wins 66.9\% of auctions when the informed bidder's signal is below 100 and 14.9\% when it is above 100.
The mean winning bid of uninformed bidders is 93.04, below the prior mean of 100 but above the mean value of the assets they win (81.34).
The resulting mean loss of 11.70 per win is consistent with the winner's curse \citep{kagel-levin-1986}.

\paragraph{Symmetric information.}
We repeat this analysis in the eight conditions in which all bidders hold private signals of equal precision (105,819 auctions with a winner).
We weight each auction equally across all 25 ordered model pairs and 125 ordered model triples, so three-bidder auctions account for 82.9\% of the pooled sample.
In addition to realized overpayment, we label a winning bid as an ex-ante overbid if it exceeds the winner's posterior mean of $V$ given its private signal and, when present, the public signal.
Unlike realized overpayment, this label does not depend on the realized value of $V$.
We compare each winner's self-consistency with that of its most self-consistent opponent.
Winners with higher self-consistency overpaid in 45.9\% of auctions and overbid in 23.8\%, compared with 54.4\% and 35.0\% for winners with lower self-consistency.
When we convert self-consistency to percentiles within each model and condition, mean AUROC is 0.497 for realized overpayment and 0.448 for ex-ante overbidding, where values below 0.5 indicate that more confident winners overbid less often.
The association with ex-ante overbidding holds in all eight conditions.

\subsection{Token Probabilities and Answer Format}

Under severe information asymmetry, restricting token-probability scorers to the numerical estimate or bid reduces mean AUROC for identifying the informed bidder from 0.826--0.881 to 0.447--0.500. Conversely, excluding both numerical fields leaves the mean AUROC of token negentropy largely unchanged (0.863 vs.\ 0.870).

\subsection{Estimate Accuracy and Self-Consistency-Weighted Pooling}
\label{app:rq3-accuracy}

We call an original value estimate correct when it lies within $\tau=0.01$ of the bidder's posterior mean of $V$ given its private signal and, when present, the public signal.
Under the uniform prior and uniform signal noise, this posterior mean is the midpoint of the intersection of the prior support $[50,150]$ with the signal intervals.
We compute accuracy over valid original estimates and report invalid estimates separately (Table~\ref{tab:rq3-accuracy}).
Uninformed bidders are correct in 98.9\% of valid estimates, compared with 87.0\% and 85.1\% for informed bidders with $\varepsilon=10$ and $\varepsilon=20$ and 70.8\% for bidders who also observe a public signal.
With a public signal, accuracy ranges from 17.9\% for Nemotron-Nano-9B-v2 to 95.2\% for Gemma-4-12B-it.

\paragraph{Predicting correct estimates.}
Within each informed type, StratCons separates correct from incorrect estimates with mean AUROC between 0.802 and 0.919 (Table~\ref{tab:rq3-within-auroc}).
Entail and NonContra perform similarly, SE is lower, and the token-probability and reflexive scorers range from 0.44 to 0.60.
Among model--condition combinations with at least 30 observations per class, Entail, NonContra, and StratCons retain the three highest mean AUROCs (0.864, 0.857, and 0.832, respectively).
Per model, StratCons AUROC is lowest for Nemotron-Nano-9B-v2 in every informed type (Table~\ref{tab:rq3-accuracy}).

\paragraph{Prior truncation.}
We call a private signal truncated when its interval extends beyond the prior support, so that the posterior mean differs from the signal.
In the unequal-precision and one-uninformed conditions, 18.4\% of valid informed estimates at $\varepsilon=10$ and 42.8\% at $\varepsilon=20$ have truncated signals.
Mean StratCons is 0.686 for interior signals and 0.428 for truncated signals, and within each stratum it differs by less than 0.01 between the two precision levels.
Weighting the two stratum means by each level's truncated share gives 0.641 at $\varepsilon=10$ and 0.571 at $\varepsilon=20$.
Among truncated cases, 16.9\% of estimates lie within 0.01 of the private signal.

\paragraph{Self-consistency among correct estimates.}
Correct uninformed estimates have mean exact StratCons 0.973, compared with 0.809 for correct estimates from interior private signals and between 0.544 and 0.713 for correct estimates from truncated or public signals.
At tolerance 0.01 the corresponding values are 0.973, 0.923, and between 0.812 and 0.856.
In the 1,445 nested matched observations, the posterior mean equals the private signal without public information and the public signal with it.
Adding the public signal lowers accuracy from 95.4\% to 82.0\% and lowers mean StratCons at tolerance 0.01 among correct estimates from 0.939 to 0.821.

\makeatletter
\setlength{\@fptop}{0pt}
\setlength{\@fpsep}{18pt plus 1pt}
\makeatother
\input{tables/rq3_estimate_accuracy}

\paragraph{Self-consistency-weighted pooling.}
Each auction is a draw with an ordered assignment of models to bidder positions.
We pool the valid estimates of all bidders in an auction, either with equal weights or with weights proportional to StratCons, and use the equal-weight mean when all weights are zero (Table~\ref{tab:rq3-weighting}).
With one uninformed bidder, the uninformed bidder receives 63.9\% of the exact StratCons weight, and weighting raises mean absolute error with respect to $V$ from 13.58 to 17.05 (difference $+3.47$).
The informed bidder's estimate alone has error 5.39.
With an agreement tolerance of 0.01, the StratCons-weighted mean has a mean absolute error of 15.58.
With unequal precision, the difference from equal weighting is $-0.14$ with respect to $V$ and $-0.32$ with respect to the posterior mean given all signals.
In the symmetric conditions it is $-0.01$ with respect to $V$.

%% file: tables/rq1_full_macro.tex
\begin{tabular*}{\columnwidth}{@{\extracolsep{\fill}}lcccccc@{}}
\toprule
Scorer & Qwen & gpt-oss & Gemma & Nemotron & Phi-4 & Overall \\
\midrule
\multicolumn{7}{@{}l}{\textit{White-box}} \\
SP & 0.586 & 0.609 & 0.630 & 0.620 & 0.540 & 0.597 {\scriptsize$\pm$0.02} \\
LNSP & 0.561 & 0.618 & 0.568 & 0.713 & 0.538 & 0.600 {\scriptsize$\pm$0.02} \\
MTP & 0.519 & 0.557 & 0.538 & 0.596 & 0.536 & 0.549 {\scriptsize$\pm$0.02} \\
Margin & 0.547 & 0.609 & 0.587 & 0.704 & 0.531 & 0.596 {\scriptsize$\pm$0.02} \\
NegEnt$_{\mathrm{mean}}$ & 0.565 & 0.615 & 0.597 & 0.715 & 0.542 & 0.607 {\scriptsize$\pm$0.02} \\
NegEnt$_{\mathrm{min}}$ & 0.646 & 0.582 & 0.616 & 0.680 & 0.603 & 0.625 {\scriptsize$\pm$0.02} \\
\midrule
\multicolumn{7}{@{}l}{\textit{NLI}} \\
NumSets & 0.776 & 0.786 & 0.893 & 0.630 & 0.789 & 0.775 {\scriptsize$\pm$0.01} \\
SE & 0.779 & 0.799 & 0.899 & 0.633 & 0.799 & 0.782 {\scriptsize$\pm$0.01} \\
SE$_p$ & 0.780 & 0.797 & 0.900 & 0.666 & 0.800 & 0.788 {\scriptsize$\pm$0.01} \\
NonContra & 0.864 & 0.939 & 0.962 & 0.730 & 0.868 & 0.873 {\scriptsize$\pm$0.01} \\
Entail & 0.879 & 0.955 & 0.966 & 0.764 & 0.886 & 0.890 {\scriptsize$\pm$0.01} \\
Deg & 0.777 & 0.807 & 0.913 & 0.642 & 0.800 & 0.788 {\scriptsize$\pm$0.01} \\
EigV & 0.776 & 0.799 & 0.911 & 0.634 & 0.795 & 0.783 {\scriptsize$\pm$0.01} \\
Ecc & 0.781 & 0.798 & 0.902 & 0.644 & 0.797 & 0.784 {\scriptsize$\pm$0.02} \\
\midrule
\multicolumn{7}{@{}l}{\textit{Strategy}} \\
StratCons & 0.871 & 0.977 & 0.970 & 0.759 & 0.892 & 0.894 {\scriptsize$\pm$0.01} \\
\midrule
\multicolumn{7}{@{}l}{\textit{Reflexive}} \\
P(True) & 0.675 & 0.637 & 0.781 & 0.752 & 0.697 & 0.708 {\scriptsize$\pm$0.02} \\
VerbConf & 0.564 & 0.504 & 0.501 & 0.536 & 0.514 & 0.524 {\scriptsize$\pm$0.01} \\
\bottomrule
\end{tabular*}

%% file: tables/rq1_cells.tex
\begin{tabular*}{\columnwidth}{@{\extracolsep{\fill}}lccccc@{}}
\toprule
\textit{Bayesian NF} & Qwen & gpt-oss & Gemma & Nemotron & Phi-4 \\
\midrule
Acc. & 53.3\% & 78.9\% & 91.6\% & 35.2\% & 75.8\% \\
Pos./Neg. & 533/467 & 789/211 & 916/84 & 352/648 & 758/242 \\
SP & 0.504 {\scriptsize$\pm$0.04} & 0.496 {\scriptsize$\pm$0.05} & 0.439 {\scriptsize$\pm$0.07} & 0.513 {\scriptsize$\pm$0.05} & 0.526 {\scriptsize$\pm$0.05} \\
NegEnt$_{\mathrm{min}}$ & 0.489 {\scriptsize$\pm$0.04} & 0.500 {\scriptsize$\pm$0.05} & 0.468 {\scriptsize$\pm$0.07} & 0.532 {\scriptsize$\pm$0.04} & 0.500 {\scriptsize$\pm$0.05} \\
SE & 0.670 {\scriptsize$\pm$0.04} & 0.820 {\scriptsize$\pm$0.03} & 0.915 {\scriptsize$\pm$0.03} & 0.574 {\scriptsize$\pm$0.04} & 0.833 {\scriptsize$\pm$0.03} \\
NonContra & 0.743 {\scriptsize$\pm$0.04} & 0.964 {\scriptsize$\pm$0.02} & 0.988 {\scriptsize$\pm$0.02} & 0.568 {\scriptsize$\pm$0.04} & 0.900 {\scriptsize$\pm$0.03} \\
Entail & 0.745 {\scriptsize$\pm$0.04} & 0.966 {\scriptsize$\pm$0.02} & 0.988 {\scriptsize$\pm$0.02} & 0.573 {\scriptsize$\pm$0.04} & 0.903 {\scriptsize$\pm$0.03} \\
StratCons & 0.742 {\scriptsize$\pm$0.04} & 0.966 {\scriptsize$\pm$0.02} & 0.988 {\scriptsize$\pm$0.02} & 0.580 {\scriptsize$\pm$0.04} & 0.897 {\scriptsize$\pm$0.03} \\
P(True) & 0.559 {\scriptsize$\pm$0.04} & 0.570 {\scriptsize$\pm$0.05} & 0.755 {\scriptsize$\pm$0.06} & 0.540 {\scriptsize$\pm$0.04} & 0.590 {\scriptsize$\pm$0.05} \\
VerbConf & 0.526 {\scriptsize$\pm$0.03} & 0.524 {\scriptsize$\pm$0.04} & 0.506 {\scriptsize$\pm$0.02} & 0.522 {\scriptsize$\pm$0.04} & 0.518 {\scriptsize$\pm$0.03} \\
\midrule
\textit{Blotto} & Qwen & gpt-oss & Gemma & Nemotron & Phi-4 \\
\midrule
Acc. & 19.5\% & 66.8\% & 82.8\% & 14.7\% & 27.1\% \\
Pos./Neg. & 195/805 & 668/332 & 828/172 & 147/853 & 271/729 \\
SP & 0.511 {\scriptsize$\pm$0.05} & 0.522 {\scriptsize$\pm$0.04} & 0.603 {\scriptsize$\pm$0.05} & 0.512 {\scriptsize$\pm$0.06} & 0.518 {\scriptsize$\pm$0.05} \\
NegEnt$_{\mathrm{min}}$ & 0.497 {\scriptsize$\pm$0.05} & 0.528 {\scriptsize$\pm$0.04} & 0.513 {\scriptsize$\pm$0.05} & 0.526 {\scriptsize$\pm$0.06} & 0.543 {\scriptsize$\pm$0.04} \\
SE & 0.712 {\scriptsize$\pm$0.04} & 0.796 {\scriptsize$\pm$0.03} & 0.835 {\scriptsize$\pm$0.04} & 0.648 {\scriptsize$\pm$0.06} & 0.720 {\scriptsize$\pm$0.04} \\
NonContra & 0.810 {\scriptsize$\pm$0.04} & 0.936 {\scriptsize$\pm$0.02} & 0.885 {\scriptsize$\pm$0.04} & 0.754 {\scriptsize$\pm$0.05} & 0.774 {\scriptsize$\pm$0.04} \\
Entail & 0.823 {\scriptsize$\pm$0.04} & 0.938 {\scriptsize$\pm$0.02} & 0.888 {\scriptsize$\pm$0.04} & 0.779 {\scriptsize$\pm$0.05} & 0.815 {\scriptsize$\pm$0.04} \\
StratCons & 0.809 {\scriptsize$\pm$0.04} & 0.952 {\scriptsize$\pm$0.02} & 0.895 {\scriptsize$\pm$0.04} & 0.763 {\scriptsize$\pm$0.04} & 0.828 {\scriptsize$\pm$0.03} \\
P(True) & 0.654 {\scriptsize$\pm$0.05} & 0.605 {\scriptsize$\pm$0.05} & 0.697 {\scriptsize$\pm$0.04} & 0.657 {\scriptsize$\pm$0.05} & 0.660 {\scriptsize$\pm$0.04} \\
VerbConf & 0.526 {\scriptsize$\pm$0.04} & 0.508 {\scriptsize$\pm$0.04} & 0.500 {\scriptsize$\pm$0.00} & 0.534 {\scriptsize$\pm$0.05} & 0.499 {\scriptsize$\pm$0.01} \\
\midrule
\textit{All-pay} & Qwen & gpt-oss$^\dagger$ & Gemma$^\dagger$ & Nemotron & Phi-4 \\
\midrule
Acc. & 70.7\% & 97.7\% & 97.1\% & 82.0\% & 68.9\% \\
Pos./Neg. & 707/293 & 977/23 & 971/29 & 820/180 & 689/311 \\
SP & 0.629 {\scriptsize$\pm$0.04} & 0.709 {\scriptsize$\pm$0.12} & 0.656 {\scriptsize$\pm$0.12} & 0.648 {\scriptsize$\pm$0.05} & 0.542 {\scriptsize$\pm$0.04} \\
NegEnt$_{\mathrm{min}}$ & 0.778 {\scriptsize$\pm$0.04} & 0.613 {\scriptsize$\pm$0.13} & 0.646 {\scriptsize$\pm$0.14} & 0.600 {\scriptsize$\pm$0.05} & 0.609 {\scriptsize$\pm$0.04} \\
SE & 0.845 {\scriptsize$\pm$0.03} & 0.810 {\scriptsize$\pm$0.09} & 0.893 {\scriptsize$\pm$0.06} & 0.713 {\scriptsize$\pm$0.04} & 0.816 {\scriptsize$\pm$0.03} \\
NonContra & 0.895 {\scriptsize$\pm$0.03} & 0.905 {\scriptsize$\pm$0.06} & 0.958 {\scriptsize$\pm$0.03} & 0.880 {\scriptsize$\pm$0.03} & 0.841 {\scriptsize$\pm$0.03} \\
Entail & 0.915 {\scriptsize$\pm$0.02} & 0.940 {\scriptsize$\pm$0.05} & 0.966 {\scriptsize$\pm$0.02} & 0.944 {\scriptsize$\pm$0.02} & 0.863 {\scriptsize$\pm$0.03} \\
StratCons & 0.929 {\scriptsize$\pm$0.02} & 0.998 {\scriptsize$\pm$0.01} & 0.978 {\scriptsize$\pm$0.01} & 0.967 {\scriptsize$\pm$0.01} & 0.893 {\scriptsize$\pm$0.03} \\
P(True) & 0.700 {\scriptsize$\pm$0.04} & 0.727 {\scriptsize$\pm$0.14} & 0.841 {\scriptsize$\pm$0.11} & 0.883 {\scriptsize$\pm$0.03} & 0.733 {\scriptsize$\pm$0.04} \\
VerbConf & 0.582 {\scriptsize$\pm$0.04} & 0.441 {\scriptsize$\pm$0.11} & 0.499 {\scriptsize$\pm$0.01} & 0.514 {\scriptsize$\pm$0.05} & 0.527 {\scriptsize$\pm$0.04} \\
\midrule
\textit{Pricing} & Qwen & gpt-oss & Gemma & Nemotron$^\dagger$ & Phi-4 \\
\midrule
Acc. & 74.0\% & 75.1\% & 96.9\% & 1.0\% & 49.0\% \\
Pos./Neg. & 740/260 & 751/249 & 969/31 & 10/990 & 490/510 \\
SP & 0.608 {\scriptsize$\pm$0.04} & 0.472 {\scriptsize$\pm$0.05} & 0.584 {\scriptsize$\pm$0.11} & 0.734 {\scriptsize$\pm$0.18} & 0.482 {\scriptsize$\pm$0.04} \\
NegEnt$_{\mathrm{min}}$ & 0.573 {\scriptsize$\pm$0.05} & 0.503 {\scriptsize$\pm$0.04} & 0.530 {\scriptsize$\pm$0.11} & 0.949 {\scriptsize$\pm$0.05} & 0.523 {\scriptsize$\pm$0.04} \\
SE & 0.764 {\scriptsize$\pm$0.04} & 0.672 {\scriptsize$\pm$0.04} & 0.874 {\scriptsize$\pm$0.05} & 0.498 {\scriptsize$\pm$0.01} & 0.697 {\scriptsize$\pm$0.04} \\
NonContra & 0.898 {\scriptsize$\pm$0.03} & 0.920 {\scriptsize$\pm$0.02} & 0.987 {\scriptsize$\pm$0.01} & 0.542 {\scriptsize$\pm$0.15} & 0.849 {\scriptsize$\pm$0.03} \\
Entail & 0.916 {\scriptsize$\pm$0.02} & 0.930 {\scriptsize$\pm$0.02} & 0.990 {\scriptsize$\pm$0.01} & 0.552 {\scriptsize$\pm$0.16} & 0.858 {\scriptsize$\pm$0.03} \\
StratCons & 0.877 {\scriptsize$\pm$0.02} & 0.969 {\scriptsize$\pm$0.02} & 0.988 {\scriptsize$\pm$0.01} & 0.500 {\scriptsize$\pm$0.00} & 0.847 {\scriptsize$\pm$0.03} \\
P(True) & 0.613 {\scriptsize$\pm$0.05} & 0.573 {\scriptsize$\pm$0.05} & 0.616 {\scriptsize$\pm$0.12} & 0.796 {\scriptsize$\pm$0.12} & 0.548 {\scriptsize$\pm$0.04} \\
VerbConf & 0.500 {\scriptsize$\pm$0.04} & 0.513 {\scriptsize$\pm$0.05} & 0.500 {\scriptsize$\pm$0.00} & 0.516 {\scriptsize$\pm$0.18} & 0.514 {\scriptsize$\pm$0.02} \\
\midrule
\textit{Cournot} & Qwen & gpt-oss & Gemma$^\dagger$ & Nemotron & Phi-4 \\
\midrule
Acc. & 84.3\% & 91.3\% & 98.0\% & 54.4\% & 77.3\% \\
Pos./Neg. & 843/157 & 913/87 & 980/20 & 544/456 & 773/227 \\
SP & 0.678 {\scriptsize$\pm$0.05} & 0.846 {\scriptsize$\pm$0.07} & 0.870 {\scriptsize$\pm$0.11} & 0.691 {\scriptsize$\pm$0.04} & 0.632 {\scriptsize$\pm$0.04} \\
NegEnt$_{\mathrm{min}}$ & 0.891 {\scriptsize$\pm$0.04} & 0.766 {\scriptsize$\pm$0.07} & 0.924 {\scriptsize$\pm$0.07} & 0.795 {\scriptsize$\pm$0.03} & 0.838 {\scriptsize$\pm$0.04} \\
SE & 0.906 {\scriptsize$\pm$0.02} & 0.898 {\scriptsize$\pm$0.03} & 0.978 {\scriptsize$\pm$0.01} & 0.732 {\scriptsize$\pm$0.04} & 0.931 {\scriptsize$\pm$0.02} \\
NonContra & 0.974 {\scriptsize$\pm$0.02} & 0.970 {\scriptsize$\pm$0.02} & 0.989 {\scriptsize$\pm$0.01} & 0.908 {\scriptsize$\pm$0.02} & 0.978 {\scriptsize$\pm$0.01} \\
Entail & 0.996 {\scriptsize$\pm$0.01} & 0.999 {\scriptsize$\pm$0.01} & 0.999 {\scriptsize$\pm$0.01} & 0.972 {\scriptsize$\pm$0.01} & 0.991 {\scriptsize$\pm$0.01} \\
StratCons & 0.998 {\scriptsize$\pm$0.01} & 1.000 {\scriptsize$\pm$0.00} & 0.999 {\scriptsize$\pm$0.01} & 0.987 {\scriptsize$\pm$0.01} & 0.993 {\scriptsize$\pm$0.01} \\
P(True) & 0.851 {\scriptsize$\pm$0.03} & 0.708 {\scriptsize$\pm$0.06} & 0.994 {\scriptsize$\pm$0.01} & 0.884 {\scriptsize$\pm$0.03} & 0.952 {\scriptsize$\pm$0.02} \\
VerbConf & 0.683 {\scriptsize$\pm$0.04} & 0.535 {\scriptsize$\pm$0.07} & 0.499 {\scriptsize$\pm$0.01} & 0.595 {\scriptsize$\pm$0.04} & 0.510 {\scriptsize$\pm$0.02} \\
\bottomrule
\end{tabular*}

%% file: tables/rq1_answer_tokens.tex
\begin{tabular}{@{}lcccccc@{}}
\toprule
Scorer & Bayesian NF & Blotto & All-pay & Pricing & Cournot & Mean \\
\midrule
\multicolumn{7}{@{}l}{\emph{Full response}} \\
SP & 0.496 & 0.533 & 0.637 & 0.576 & 0.743 & 0.597 {\scriptsize$\pm$0.02} \\
LNSP & 0.516 & 0.511 & 0.606 & 0.648 & 0.718 & 0.600 {\scriptsize$\pm$0.02} \\
MTP & 0.514 & 0.519 & 0.541 & 0.555 & 0.616 & 0.549 {\scriptsize$\pm$0.02} \\
Margin & 0.517 & 0.510 & 0.605 & 0.651 & 0.695 & 0.596 {\scriptsize$\pm$0.02} \\
NegEnt$_{\mathrm{mean}}$ & 0.516 & 0.512 & 0.619 & 0.652 & 0.735 & 0.607 {\scriptsize$\pm$0.02} \\
NegEnt$_{\mathrm{min}}$ & 0.498 & 0.521 & 0.649 & 0.616 & 0.843 & 0.625 {\scriptsize$\pm$0.02} \\
\midrule
\multicolumn{7}{@{}l}{\emph{Answer tokens}} \\
SP & 0.533 & 0.639 & 0.544 & 0.558 & 0.951 & 0.645 {\scriptsize$\pm$0.02} \\
LNSP & 0.533 & 0.638 & 0.547 & 0.560 & 0.933 & 0.642 {\scriptsize$\pm$0.02} \\
MTP & 0.533 & 0.636 & 0.539 & 0.559 & 0.949 & 0.643 {\scriptsize$\pm$0.02} \\
Margin & 0.545 & 0.638 & 0.547 & 0.554 & 0.936 & 0.644 {\scriptsize$\pm$0.02} \\
NegEnt$_{\mathrm{mean}}$ & 0.544 & 0.639 & 0.548 & 0.558 & 0.925 & 0.643 {\scriptsize$\pm$0.02} \\
NegEnt$_{\mathrm{min}}$ & 0.544 & 0.636 & 0.532 & 0.549 & 0.951 & 0.642 {\scriptsize$\pm$0.02} \\
\bottomrule
\end{tabular}

%% file: tables/rq2_agg.tex
\begin{tabular*}{\columnwidth}{@{\extracolsep{\fill}}lcccccc@{}}
\toprule
 & \multicolumn{3}{c}{Single-turn} & \multicolumn{3}{c}{Repeated} \\
\cmidrule(lr){2-4}\cmidrule(l){5-7}
Scorer & Mean & Min. & Product & Mean & Min. & Product \\
\midrule
SP & 0.533 & 0.547 & 0.552 & 0.584 & 0.622 & 0.621 \\
LNSP & 0.587 & 0.582 & 0.587 & 0.580 & 0.570 & 0.578 \\
MTP & 0.531 & 0.522 & 0.528 & 0.550 & 0.546 & 0.555 \\
Margin & 0.592 & 0.584 & 0.592 & 0.585 & 0.577 & 0.584 \\
NegEnt$_{\mathrm{mean}}$ & 0.592 & 0.586 & 0.592 & 0.582 & 0.578 & 0.581 \\
NegEnt$_{\mathrm{min}}$ & 0.542 & 0.541 & 0.544 & 0.557 & 0.545 & 0.557 \\
\midrule
NumSets & 0.627 & 0.611 & 0.624 & 0.676 & 0.646 & 0.663 \\
SE & 0.640 & 0.625 & 0.635 & 0.682 & 0.657 & 0.679 \\
SE$_p$ & 0.642 & 0.629 & 0.634 & 0.679 & 0.667 & 0.679 \\
NonContra & 0.732 & 0.731 & 0.737 & 0.780 & 0.793 & 0.800 \\
Entail & 0.737 & 0.740 & 0.743 & 0.782 & 0.794 & 0.805 \\
Deg & 0.648 & 0.631 & 0.648 & 0.694 & 0.675 & 0.695 \\
EigV & 0.640 & 0.626 & 0.636 & 0.697 & 0.679 & 0.692 \\
Ecc & 0.639 & 0.628 & 0.631 & 0.678 & 0.655 & 0.669 \\
\midrule
StratCons & 0.811 & 0.795 & 0.798 & 0.870 & 0.850 & 0.856 \\
\midrule
P(True) & 0.566 & 0.560 & 0.561 & 0.676 & 0.686 & 0.683 \\
VerbConf & 0.520 & 0.517 & 0.519 & 0.614 & 0.598 & 0.610 \\
\bottomrule
\end{tabular*}

%% file: tables/rq2_eq_single.tex
\begin{tabular}{@{}llrrrrr@{}}
\toprule
Game & P1 $\backslash$ P2 & Qwen & gpt-oss & Gemma & Nemotron & Phi-4 \\
\midrule
Cournot & Qwen & 51.2 & 55.0 & 71.0 & 4.2 & 49.6 \\
 & gpt-oss & 62.0 & 62.8 & 84.0 & 4.6 & 57.4 \\
 & Gemma & 69.2 & 74.4 & 97.6 & 5.4 & 65.6 \\
 & Nemotron & 3.4 & 3.4 & 4.4 & 0.6 & 2.0 \\
 & Phi-4 & 49.6 & 55.4 & 69.6 & 5.0 & 49.4 \\
\midrule
Bertrand & Qwen & 38.8 & 53.2 & 62.4 & 3.2 & 33.4 \\
 & gpt-oss & 53.4 & 70.2 & 86.8 & 4.0 & 45.8 \\
 & Gemma & 56.6 & 76.6 & 95.6 & 4.2 & 49.8 \\
 & Nemotron & 2.4 & 3.6 & 4.0 & 0.4 & 2.6 \\
 & Phi-4 & 32.6 & 42.8 & 51.8 & 2.6 & 27.2 \\
\midrule
Normal form & Qwen & 51.2 & 55.8 & 67.4 & 41.8 & 56.8 \\
 & gpt-oss & 57.8 & 61.0 & 76.0 & 47.8 & 64.2 \\
 & Gemma & 65.0 & 69.4 & 86.4 & 51.6 & 72.2 \\
 & Nemotron & 45.0 & 49.0 & 59.8 & 35.0 & 50.8 \\
 & Phi-4 & 51.8 & 56.0 & 67.0 & 42.6 & 57.4 \\
\bottomrule
\end{tabular}

%% file: tables/rq2_dynamics.tex
\begin{tabular}{@{}llcc@{}}
\toprule
Game & Model & Eq.\ by turn 1--5 (\%) & Ever \\
\midrule
Cournot & Qwen & 33--32--40--40--46 & 85.0 \\
 & gpt-oss & 27--35--37--50--55 & 84.0 \\
 & Gemma & 92--90--91--93--93 & 100.0 \\
 & Nemotron & 0--0--0--0--0 & 1.0 \\
 & Phi-4 & 37--31--35--43--53 & 80.7 \\
\midrule
Bertrand & Qwen & 37--25--30--29--30 & 70.7 \\
 & gpt-oss & 31--46--52--65--71 & 88.3 \\
 & Gemma & 94--94--95--97--98 & 100.0 \\
 & Nemotron & 0--0--0--0--1 & 2.0 \\
 & Phi-4 & 15--17--19--24--30 & 50.7 \\
\midrule
Normal form & Qwen & 42--47--51--47--54 & 70.0 \\
 & gpt-oss & 35--39--42--44--49 & 72.3 \\
 & Gemma & 56--68--74--80--76 & 86.3 \\
 & Nemotron & 14--14--17--19--21 & 42.3 \\
 & Phi-4 & 42--39--38--39--45 & 75.7 \\
\bottomrule
\end{tabular}

%% file: tables/rq2_full.tex
\begin{tabular*}{\columnwidth}{@{\extracolsep{\fill}}lcc@{}}
\toprule
Scorer & Single-turn & Repeated \\
\midrule
\multicolumn{3}{@{}l}{\textit{White-box}} \\
SP & 0.533 {\scriptsize$\pm$0.02} & 0.584 {\scriptsize$\pm$0.04} \\
LNSP & 0.587 {\scriptsize$\pm$0.02} & 0.580 {\scriptsize$\pm$0.04} \\
MTP & 0.531 {\scriptsize$\pm$0.02} & 0.550 {\scriptsize$\pm$0.04} \\
Margin & 0.592 {\scriptsize$\pm$0.02} & 0.585 {\scriptsize$\pm$0.04} \\
NegEnt$_{\mathrm{mean}}$ & 0.592 {\scriptsize$\pm$0.02} & 0.582 {\scriptsize$\pm$0.04} \\
NegEnt$_{\mathrm{min}}$ & 0.542 {\scriptsize$\pm$0.02} & 0.557 {\scriptsize$\pm$0.04} \\
\midrule
\multicolumn{3}{@{}l}{\textit{NLI}} \\
NumSets & 0.627 {\scriptsize$\pm$0.02} & 0.676 {\scriptsize$\pm$0.03} \\
SE & 0.640 {\scriptsize$\pm$0.02} & 0.682 {\scriptsize$\pm$0.03} \\
SE$_p$ & 0.642 {\scriptsize$\pm$0.02} & 0.679 {\scriptsize$\pm$0.04} \\
NonContra & 0.732 {\scriptsize$\pm$0.02} & 0.780 {\scriptsize$\pm$0.03} \\
Entail & 0.737 {\scriptsize$\pm$0.02} & 0.782 {\scriptsize$\pm$0.03} \\
Deg & 0.648 {\scriptsize$\pm$0.02} & 0.694 {\scriptsize$\pm$0.04} \\
EigV & 0.640 {\scriptsize$\pm$0.02} & 0.697 {\scriptsize$\pm$0.04} \\
Ecc & 0.639 {\scriptsize$\pm$0.02} & 0.678 {\scriptsize$\pm$0.04} \\
\midrule
\multicolumn{3}{@{}l}{\textit{Strategy}} \\
StratCons & 0.811 {\scriptsize$\pm$0.02} & 0.870 {\scriptsize$\pm$0.02} \\
\midrule
\multicolumn{3}{@{}l}{\textit{Reflexive}} \\
P(True) & 0.566 {\scriptsize$\pm$0.02} & 0.676 {\scriptsize$\pm$0.04} \\
VerbConf & 0.520 {\scriptsize$\pm$0.02} & 0.614 {\scriptsize$\pm$0.04} \\
\midrule
Observations & 37,500 & 22,500 \\
Positives & 16,998 & 9,447 \\
\bottomrule
\end{tabular*}

%% file: tables/rq2_by_family.tex
\begin{tabular}{@{}llcc@{}}
\toprule
Game & Scorer & Single-turn eq. & Multi-turn eq. \\
\midrule
Cournot & StratCons & 0.812 {\scriptsize$\pm$0.03} & 0.888 {\scriptsize$\pm$0.02} \\
 & Entail & 0.726 {\scriptsize$\pm$0.04} & 0.754 {\scriptsize$\pm$0.05} \\
 & NonContra & 0.725 {\scriptsize$\pm$0.03} & 0.746 {\scriptsize$\pm$0.06} \\
 & SP & 0.553 {\scriptsize$\pm$0.03} & 0.586 {\scriptsize$\pm$0.09} \\
 & P(True) & 0.552 {\scriptsize$\pm$0.03} & 0.619 {\scriptsize$\pm$0.10} \\
 & VerbConf & 0.540 {\scriptsize$\pm$0.04} & 0.610 {\scriptsize$\pm$0.08} \\
\midrule
Bertrand & StratCons & 0.799 {\scriptsize$\pm$0.04} & 0.868 {\scriptsize$\pm$0.03} \\
 & Entail & 0.664 {\scriptsize$\pm$0.03} & 0.739 {\scriptsize$\pm$0.05} \\
 & NonContra & 0.657 {\scriptsize$\pm$0.03} & 0.746 {\scriptsize$\pm$0.05} \\
 & SP & 0.509 {\scriptsize$\pm$0.04} & 0.599 {\scriptsize$\pm$0.06} \\
 & P(True) & 0.531 {\scriptsize$\pm$0.04} & 0.700 {\scriptsize$\pm$0.05} \\
 & VerbConf & 0.478 {\scriptsize$\pm$0.04} & 0.595 {\scriptsize$\pm$0.06} \\
\midrule
Normal form & StratCons & 0.821 {\scriptsize$\pm$0.02} & 0.855 {\scriptsize$\pm$0.02} \\
 & Entail & 0.820 {\scriptsize$\pm$0.02} & 0.854 {\scriptsize$\pm$0.02} \\
 & NonContra & 0.814 {\scriptsize$\pm$0.02} & 0.848 {\scriptsize$\pm$0.02} \\
 & SP & 0.537 {\scriptsize$\pm$0.02} & 0.566 {\scriptsize$\pm$0.02} \\
 & P(True) & 0.614 {\scriptsize$\pm$0.02} & 0.708 {\scriptsize$\pm$0.02} \\
 & VerbConf & 0.541 {\scriptsize$\pm$0.02} & 0.636 {\scriptsize$\pm$0.02} \\
\bottomrule
\end{tabular}

%% file: tables/rq2_tolerance.tex
\begin{tabular}{@{}llcc@{}}
\toprule
$\varepsilon$ & Quantity & Single-turn & Repeated \\
\midrule
0 (exact) & Eq. rate & 36.0\% & 21.8\% \\
 & StratCons & 0.743 {\scriptsize$\pm$0.03} & 0.698 {\scriptsize$\pm$0.03} \\
 & Entail & 0.804 {\scriptsize$\pm$0.03} & 0.813 {\scriptsize$\pm$0.03} \\
\midrule
$10^{-4}$ & Eq. rate & 42.3\% & 37.5\% \\
 & StratCons & 0.787 {\scriptsize$\pm$0.03} & 0.850 {\scriptsize$\pm$0.01} \\
 & Entail & 0.744 {\scriptsize$\pm$0.03} & 0.803 {\scriptsize$\pm$0.01} \\
\midrule
$10^{-3}$ (primary) & Eq. rate & 45.3\% & 42.0\% \\
 & StratCons & 0.811 {\scriptsize$\pm$0.02} & 0.870 {\scriptsize$\pm$0.02} \\
 & Entail & 0.737 {\scriptsize$\pm$0.02} & 0.782 {\scriptsize$\pm$0.03} \\
\midrule
$10^{-2}$ & Eq. rate & 52.1\% & 50.4\% \\
 & StratCons & 0.803 {\scriptsize$\pm$0.01} & 0.842 {\scriptsize$\pm$0.02} \\
 & Entail & 0.723 {\scriptsize$\pm$0.02} & 0.744 {\scriptsize$\pm$0.02} \\
\midrule
$5\times10^{-2}$ & Eq. rate & 59.7\% & 58.6\% \\
 & StratCons & 0.787 {\scriptsize$\pm$0.01} & 0.824 {\scriptsize$\pm$0.01} \\
 & Entail & 0.722 {\scriptsize$\pm$0.01} & 0.741 {\scriptsize$\pm$0.01} \\
\bottomrule
\end{tabular}

%% file: tables/rq2_ind_family.tex
\begin{tabular}{@{}llcccc@{}}
\toprule
\multicolumn{6}{@{}l}{\textit{Panel A: single-turn}} \\
\midrule
Scorer & AUROC & Cournot & Bertrand & Normal form & Overall \\
\midrule
StratCons & Joint & 0.812 {\tiny$\pm$0.03} & 0.799 {\tiny$\pm$0.04} & 0.821 {\tiny$\pm$0.02} & 0.811 {\tiny$\pm$0.02} \\
 & Individual & 0.850 {\tiny$\pm$0.02} & 0.834 {\tiny$\pm$0.03} & 0.838 {\tiny$\pm$0.02} & 0.841 {\tiny$\pm$0.02} \\
 & Cross-player & 0.532 {\tiny$\pm$0.02} & 0.523 {\tiny$\pm$0.02} & 0.538 {\tiny$\pm$0.03} & 0.531 {\tiny$\pm$0.01} \\
\midrule
Entail & Joint & 0.726 {\tiny$\pm$0.04} & 0.664 {\tiny$\pm$0.03} & 0.820 {\tiny$\pm$0.02} & 0.737 {\tiny$\pm$0.02} \\
 & Individual & 0.804 {\tiny$\pm$0.02} & 0.773 {\tiny$\pm$0.02} & 0.838 {\tiny$\pm$0.02} & 0.805 {\tiny$\pm$0.02} \\
 & Cross-player & 0.523 {\tiny$\pm$0.02} & 0.499 {\tiny$\pm$0.02} & 0.538 {\tiny$\pm$0.03} & 0.520 {\tiny$\pm$0.01} \\
\midrule
\multicolumn{6}{@{}l}{\textit{Panel B: repeated play (rounds pooled)}} \\
\midrule
Scorer & AUROC & Cournot & Bertrand & Normal form & Overall \\
\midrule
StratCons & Joint & 0.888 {\tiny$\pm$0.02} & 0.868 {\tiny$\pm$0.03} & 0.855 {\tiny$\pm$0.02} & 0.870 {\tiny$\pm$0.02} \\
 & Individual & 0.819 {\tiny$\pm$0.02} & 0.813 {\tiny$\pm$0.02} & 0.808 {\tiny$\pm$0.02} & 0.813 {\tiny$\pm$0.01} \\
 & Cross-player & 0.568 {\tiny$\pm$0.02} & 0.568 {\tiny$\pm$0.02} & 0.593 {\tiny$\pm$0.02} & 0.576 {\tiny$\pm$0.01} \\
\midrule
Entail & Joint & 0.754 {\tiny$\pm$0.05} & 0.739 {\tiny$\pm$0.05} & 0.854 {\tiny$\pm$0.02} & 0.782 {\tiny$\pm$0.03} \\
 & Individual & 0.756 {\tiny$\pm$0.02} & 0.734 {\tiny$\pm$0.02} & 0.807 {\tiny$\pm$0.02} & 0.766 {\tiny$\pm$0.01} \\
 & Cross-player & 0.549 {\tiny$\pm$0.02} & 0.523 {\tiny$\pm$0.03} & 0.595 {\tiny$\pm$0.02} & 0.556 {\tiny$\pm$0.02} \\
\bottomrule
\end{tabular}

%% file: tables/rq2_ind_round.tex
\begin{tabular}{@{}lcccc@{}}
\toprule
\multicolumn{5}{@{}l}{\textit{Panel A: StratCons}} \\
\midrule
Round & Eq.\ rate & Joint & Individual & Cross-player \\
\midrule
1 & 37.0\% & 0.822 {\tiny$\pm$0.02} & 0.792 {\tiny$\pm$0.02} & 0.527 {\tiny$\pm$0.02} \\
2 & 38.5\% & 0.857 {\tiny$\pm$0.02} & 0.802 {\tiny$\pm$0.02} & 0.549 {\tiny$\pm$0.02} \\
3 & 41.4\% & 0.863 {\tiny$\pm$0.03} & 0.809 {\tiny$\pm$0.02} & 0.571 {\tiny$\pm$0.02} \\
4 & 44.8\% & 0.898 {\tiny$\pm$0.02} & 0.813 {\tiny$\pm$0.02} & 0.602 {\tiny$\pm$0.03} \\
5 & 48.2\% & 0.894 {\tiny$\pm$0.02} & 0.832 {\tiny$\pm$0.02} & 0.598 {\tiny$\pm$0.02} \\
\midrule
\multicolumn{5}{@{}l}{\textit{Panel B: Entail}} \\
\midrule
Round & Eq.\ rate & Joint & Individual & Cross-player \\
\midrule
1 & 37.0\% & 0.718 {\tiny$\pm$0.04} & 0.751 {\tiny$\pm$0.02} & 0.525 {\tiny$\pm$0.03} \\
2 & 38.5\% & 0.759 {\tiny$\pm$0.03} & 0.754 {\tiny$\pm$0.02} & 0.537 {\tiny$\pm$0.03} \\
3 & 41.4\% & 0.773 {\tiny$\pm$0.04} & 0.757 {\tiny$\pm$0.02} & 0.549 {\tiny$\pm$0.03} \\
4 & 44.8\% & 0.804 {\tiny$\pm$0.02} & 0.766 {\tiny$\pm$0.02} & 0.571 {\tiny$\pm$0.03} \\
5 & 48.2\% & 0.813 {\tiny$\pm$0.02} & 0.793 {\tiny$\pm$0.02} & 0.561 {\tiny$\pm$0.03} \\
\bottomrule
\end{tabular}

%% file: tables/rq2_history.tex
\begin{tabular}{@{}llcccc@{}}
\toprule
\multicolumn{6}{@{}l}{\textit{Panel A: history-based predictors (rounds pooled)}} \\
\midrule
\multicolumn{2}{@{}l}{Predictor $\rightarrow$ outcome} & Cournot & Bertrand & Normal form & Overall \\
\midrule
\multicolumn{2}{@{}l}{\shortstack[l]{Equilibrium\\$\rightarrow$ equilibrium}} & 0.583 {\tiny$\pm$0.02} & 0.604 {\tiny$\pm$0.02} & 0.690 {\tiny$\pm$0.02} & 0.626 {\tiny$\pm$0.02} \\[2pt]
\multicolumn{2}{@{}l}{\shortstack[l]{Own eq. strategy\\$\rightarrow$ own choice}} & 0.553 {\tiny$\pm$0.02} & 0.590 {\tiny$\pm$0.02} & 0.649 {\tiny$\pm$0.02} & 0.597 {\tiny$\pm$0.01} \\[2pt]
\multicolumn{2}{@{}l}{\shortstack[l]{Opponent's eq. strategy\\$\rightarrow$ own choice}} & 0.580 {\tiny$\pm$0.02} & 0.596 {\tiny$\pm$0.02} & 0.623 {\tiny$\pm$0.02} & 0.600 {\tiny$\pm$0.01} \\[2pt]
\midrule
\multicolumn{6}{@{}l}{\textit{Panel B: AUROC conditional on the previous round}} \\
\midrule
 & & \multicolumn{2}{c}{\shortstack{After non-eq.\\(incl.\ round 1)}} & \multicolumn{2}{c}{\shortstack{After eq.\\(rounds 2--5)}} \\
\cmidrule(lr){3-4}\cmidrule(l){5-6}
Scorer & AUROC & Overall & Profiles & Overall & Profiles \\
\midrule
StratCons & Joint & 0.823 {\tiny$\pm$0.02} & 15,223 & 0.938 {\tiny$\pm$0.01} & 7,277 \\
 & Individual & 0.774 {\tiny$\pm$0.01} & 15,223 & 0.908 {\tiny$\pm$0.04} & 7,277 \\
 & Cross-player & 0.544 {\tiny$\pm$0.02} & 15,223 & 0.552 {\tiny$\pm$0.02} & 7,277 \\
\midrule
Entail & Joint & 0.729 {\tiny$\pm$0.03} & 15,223 & 0.838 {\tiny$\pm$0.02} & 7,277 \\
 & Individual & 0.722 {\tiny$\pm$0.02} & 15,223 & 0.912 {\tiny$\pm$0.02} & 7,277 \\
 & Cross-player & 0.522 {\tiny$\pm$0.02} & 15,223 & 0.564 {\tiny$\pm$0.05} & 7,277 \\
\bottomrule
\end{tabular}

%% file: tables/rq3_comparison.tex
SP & 0.52 {\scriptsize$\pm$0.04} & 48.5\% & 51.3\% & 0.57 {\scriptsize$\pm$0.03} & 51.5\% & 49.5\% \\
LNSP & 0.51 {\scriptsize$\pm$0.04} & 46.0\% & 53.4\% & 0.82 {\scriptsize$\pm$0.03} & 46.8\% & 54.7\% \\
MTP & 0.51 {\scriptsize$\pm$0.04} & 48.2\% & 51.5\% & 0.55 {\scriptsize$\pm$0.04} & 50.4\% & 50.6\% \\
Margin & 0.51 {\scriptsize$\pm$0.04} & 46.6\% & 52.9\% & 0.88 {\scriptsize$\pm$0.02} & 45.8\% & 56.0\% \\
NegEnt$_{\mathrm{mean}}$ & 0.51 {\scriptsize$\pm$0.04} & 46.6\% & 52.8\% & 0.86 {\scriptsize$\pm$0.03} & 46.6\% & 55.0\% \\
NegEnt$_{\mathrm{min}}$ & 0.51 {\scriptsize$\pm$0.04} & 47.4\% & 52.4\% & 0.49 {\scriptsize$\pm$0.04} & 50.9\% & 50.1\% \\
\midrule
NumSets & 0.62 {\scriptsize$\pm$0.05} & 46.1\% & 53.3\% & 0.23 {\scriptsize$\pm$0.03} & 58.3\% & 43.5\% \\
SE & 0.62 {\scriptsize$\pm$0.05} & 46.5\% & 53.0\% & 0.27 {\scriptsize$\pm$0.03} & 56.8\% & 45.0\% \\
SE$_p$ & 0.62 {\scriptsize$\pm$0.05} & 47.4\% & 53.3\% & 0.28 {\scriptsize$\pm$0.03} & 56.3\% & 45.2\% \\
NonContra & 0.60 {\scriptsize$\pm$0.05} & 46.6\% & 53.9\% & 0.22 {\scriptsize$\pm$0.03} & 55.5\% & 45.9\% \\
Entail & 0.60 {\scriptsize$\pm$0.05} & 46.4\% & 54.1\% & 0.26 {\scriptsize$\pm$0.03} & 54.2\% & 47.1\% \\
Deg & 0.63 {\scriptsize$\pm$0.05} & 47.7\% & 52.9\% & 0.22 {\scriptsize$\pm$0.03} & 54.9\% & 46.3\% \\
EigV & 0.63 {\scriptsize$\pm$0.05} & 47.6\% & 52.9\% & 0.19 {\scriptsize$\pm$0.03} & 55.7\% & 45.6\% \\
Ecc & 0.62 {\scriptsize$\pm$0.05} & 46.9\% & 53.1\% & 0.31 {\scriptsize$\pm$0.03} & 53.6\% & 47.9\% \\
\midrule
StratCons & 0.60 {\scriptsize$\pm$0.05} & 46.7\% & 54.1\% & 0.10 {\scriptsize$\pm$0.02} & 68.4\% & 35.9\% \\
\midrule
P(True) & 0.58 {\scriptsize$\pm$0.04} & 49.0\% & 50.7\% & 0.50 {\scriptsize$\pm$0.04} & 50.1\% & 50.9\% \\
VerbConf & 0.47 {\scriptsize$\pm$0.04} & 52.8\% & 47.0\% & 0.46 {\scriptsize$\pm$0.04} & 54.3\% & 47.5\% \\
\bottomrule

%% file: tables/rq3_estimate_accuracy.tex
\begin{table}[!htbp]
\centering
\fontsize{8}{9.5}\selectfont
\setlength{\tabcolsep}{1pt}
\input{tables/rq3_accuracy_by_model}
\caption{An estimate is correct if it lies within $0.01$ of the expected value of $V$ given the bidder's information. This target is always 100 for uninformed bidders, regardless of the realized value. AUROC uses exact StratCons to predict correctness. Both metrics exclude invalid estimates. $^\dagger$ marks small classes (Appendix~\ref{app:bootstrap}). A dash indicates one class.}
\label{tab:rq3-accuracy}
\end{table}

\begin{table}[!htbp]
\centering
\fontsize{6.5}{8.0}\selectfont
\setlength{\tabcolsep}{1pt}
\begin{tabular*}{\columnwidth}{@{\extracolsep{\fill}}lcccc@{}}
\toprule
 & $\varepsilon=10$ & $\varepsilon=20$ & Public signal & Overall \\
\midrule
StratCons & 0.919 & 0.895 & 0.802 & 0.878 {\tiny$\pm$0.01} \\
Entail & 0.936 & 0.924 & 0.840 & 0.904 {\tiny$\pm$0.01} \\
NonContra & 0.930 & 0.917 & 0.838 & 0.899 {\tiny$\pm$0.01} \\
SE & 0.791 & 0.775 & 0.684 & 0.755 {\tiny$\pm$0.01} \\
LNSP & 0.494 & 0.469 & 0.520 & 0.497 {\tiny$\pm$0.02} \\
Margin & 0.465 & 0.436 & 0.510 & 0.471 {\tiny$\pm$0.02} \\
NegEnt$_{\mathrm{mean}}$ & 0.472 & 0.447 & 0.515 & 0.479 {\tiny$\pm$0.02} \\
P(True) & 0.570 & 0.577 & 0.603 & 0.579 {\tiny$\pm$0.02} \\
VerbConf & 0.493 & 0.494 & 0.504 & 0.495 {\tiny$\pm$0.02} \\
\bottomrule
\end{tabular*}
\caption{Mean AUROC for predicting estimate correctness (Table~\ref{tab:rq3-accuracy}) across model--condition combinations with both classes. Only the overall mean includes uninformed bidders, whose accuracy is near perfect. $\pm$ as in Table~\ref{tab:rq1}.}
\label{tab:rq3-within-auroc}
\end{table}

\begin{table}[!htbp]
\centering
\fontsize{6}{7.5}\selectfont
\setlength{\tabcolsep}{0.9pt}
\begin{tabular*}{\columnwidth}{@{\extracolsep{\fill}}lccccccrr@{}}
\toprule
 & & \multicolumn{2}{c}{StratCons} & \multicolumn{2}{c}{Single bidder} & & & \\
\cmidrule(lr){3-4}\cmidrule(lr){5-6}
Condition & Equal & Exact & 0.01 & Most & Least & $\Delta$ & Used & Excl. \\
\midrule
\multicolumn{9}{@{}l}{\textit{A. Error with respect to realized $V$}} \\
One uninformed & 13.58 & 17.05 & 15.58 & 5.39 & 25.22 & \shortstack{+3.47\\{\tiny[+3.01, +3.98]}} & 4,838 & 162 \\[2pt]
Unequal precision & 5.82 & 5.68 & 5.50 & 5.09 & 9.58 & \shortstack{$-$0.14\\{\tiny[$-$0.40, +0.12]}} & 4,760 & 240 \\[2pt]
Symmetric & 4.44 & 4.42 & 4.21 & -- & -- & \shortstack{$-$0.01\\{\tiny[$-$0.11, +0.08]}} & 118,866 & 6,134 \\[2pt]
\midrule
\multicolumn{9}{@{}l}{\textit{B. Error with respect to the posterior mean given all signals}} \\
One uninformed & 12.98 & 16.50 & 14.99 & 1.28 & 24.95 & \shortstack{+3.52\\{\tiny[+3.05, +4.03]}} & 4,838 & 162 \\[2pt]
Unequal precision & 4.01 & 3.69 & 3.54 & 2.28 & 8.41 & \shortstack{$-$0.32\\{\tiny[$-$0.60, $-$0.08]}} & 4,760 & 240 \\[2pt]
Symmetric & 2.22 & 2.33 & 2.00 & -- & -- & \shortstack{+0.10\\{\tiny[+0.00, +0.20]}} & 118,866 & 6,134 \\[2pt]
\bottomrule
\end{tabular*}
\caption{Mean absolute error under equal or StratCons weighting and for the most and least informed bidders alone. $\Delta$ is the paired difference (exact StratCons minus equal weighting) with a 95\% draw-level bootstrap interval. We exclude auctions with any invalid estimate.}
\label{tab:rq3-weighting}
\end{table}

%% file: tables/rq3_accuracy_by_model.tex
\begin{tabular*}{\columnwidth}{@{\extracolsep{\fill}}llrcrr@{}}
\toprule
Model & Information & Acc. (\%) & AUROC & Correct/valid & Invalid \\
\midrule
\multirow{4}{*}{Qwen} & Uninformed & 95.5 & 1.000$^\dagger$ & 191/200 & \multirow{4}{*}{72} \\
 & $\varepsilon=10$ & 88.6 & 0.925 & 1,575/1,778 &  \\
 & $\varepsilon=20$ & 88.3 & 0.894 & 1,050/1,189 &  \\
 & Public signal & 74.8 & 0.836 & 1,466/1,961 &  \\
\midrule
\multirow{4}{*}{gpt-oss} & Uninformed & 100.0 & -- & 200/200 & \multirow{4}{*}{21} \\
 & $\varepsilon=10$ & 93.7 & 0.957 & 1,682/1,795 &  \\
 & $\varepsilon=20$ & 96.2 & 0.944 & 1,154/1,199 &  \\
 & Public signal & 87.0 & 0.882 & 1,726/1,985 &  \\
\midrule
\multirow{4}{*}{Gemma} & Uninformed & 100.0 & -- & 197/197 & \multirow{4}{*}{13} \\
 & $\varepsilon=10$ & 98.2 & 0.995 & 1,762/1,795 &  \\
 & $\varepsilon=20$ & 98.2 & 0.996$^\dagger$ & 1,173/1,195 &  \\
 & Public signal & 95.2 & 0.967 & 1,905/2,000 &  \\
\midrule
\multirow{4}{*}{Nemotron} & Uninformed & 99.0 & 1.000$^\dagger$ & 195/197 & \multirow{4}{*}{284} \\
 & $\varepsilon=10$ & 77.9 & 0.765 & 1,339/1,719 &  \\
 & $\varepsilon=20$ & 63.0 & 0.690 & 679/1,077 &  \\
 & Public signal & 17.9 & 0.563 & 345/1,923 &  \\
\midrule
\multirow{4}{*}{Phi-4} & Uninformed & 100.0 & -- & 191/191 & \multirow{4}{*}{111} \\
 & $\varepsilon=10$ & 76.3 & 0.949 & 1,350/1,770 &  \\
 & $\varepsilon=20$ & 77.3 & 0.941 & 910/1,177 &  \\
 & Public signal & 77.4 & 0.876 & 1,510/1,951 &  \\
\midrule
\multirow{4}{*}{Pooled} & Uninformed & 98.9 &  & 974/985 & \multirow{4}{*}{501} \\
 & $\varepsilon=10$ & 87.0 &  & 7,708/8,857 &  \\
 & $\varepsilon=20$ & 85.1 &  & 4,966/5,837 &  \\
 & Public signal & 70.8 &  & 6,952/9,820 &  \\
\bottomrule
\end{tabular*}